%% file: template_plain.tex
\documentclass[a4paper,10pt,onecolumn]{article}

\usepackage[
  a4paper,
  left=25mm,
  right=25mm,
  top=13mm,
  bottom=14mm,
  includeheadfoot,
  headheight=20pt,
  headsep=4pt,
  footskip=9mm
]{geometry}

\usepackage[T1]{fontenc}
\usepackage{amsmath}
\usepackage{amssymb}
\usepackage{mathtools}
\usepackage{amsthm}
\usepackage{newtxtext}
\usepackage{microtype}
\usepackage{graphicx}
\usepackage[
  backend=biber,
  style=authoryear-comp,
  sorting=nyt,
  natbib=true,
  giveninits=true,
  uniquename=false,
  maxcitenames=2,
  maxbibnames=99,
  doi=true,
  isbn=false,
  url=false
]{biblatex}
\let\cite\textcite
\usepackage{fancyhdr}
\usepackage{caption}
\usepackage{placeins}
\usepackage{titlesec}
\usepackage{etoolbox}
\usepackage{bm}
\usepackage{tikz}
\usepackage{pgfplots}
\usepackage[compat=1.1.0]{tikz-feynman}
\usepgfplotslibrary{patchplots}
\pgfplotsset{compat=1.18}
\usetikzlibrary{positioning,shapes.misc,plotmarks}

\AtBeginEnvironment{align}{\footnotesize}
\AtBeginEnvironment{align*}{\footnotesize}

\titleformat{\section}
  {\normalfont\normalsize\bfseries}
  {\thesection.}{0.45em}{}
\titlespacing*{\section}{0pt}{1.4ex plus .5ex minus .3ex}{0.45ex}

\titleformat{\subsection}
  {\normalfont\small\bfseries}
  {\thesubsection.}{0.45em}{}
\titlespacing*{\subsection}{0pt}{1.1ex plus .4ex minus .2ex}{0.35ex}

\titleformat{\subsubsection}[runin]
  {\normalfont\small\bfseries}
  {\thesubsubsection.}{0.45em}{}[.]
\titlespacing*{\subsubsection}{0pt}{0.8ex plus .3ex minus .2ex}{0.55em}

\newcommand{\affiliation}[1]{%
  \\[0.35em]{\small\normalfont #1}%
}

\makeatletter
\renewcommand{\@maketitle}{%
  \newpage
  \null
  \vspace*{-2.1em}%
  \begin{center}%
    {\Large\bfseries \@title\par}%
    \vspace{0.65em}%
    {\normalsize \@author\par}%
  \end{center}%
  \vspace{0.25em}%
}
\makeatother

\input{macros}

\input{FeynmanDiagrams}
\title{Functional Renormalization for Nonhelical Magnetohydrodynamic Turbulence}
\author{Johannes Conrad and Martin Oberlack
  \affiliation{
    Chair of Fluid Dynamics, Graduate School of Computational Engineering\\
    TU Darmstadt, Otto-Berndt-Str. 2, 64285 Darmstadt, Germany\\
    conrad@fdy.tu-darmstadt.de
  }
}
\date{}

\begin{document}

\maketitle
\thispagestyle{fancy}

\fontsize{9}{10.7}\selectfont

\begin{abstract}
	We investigate three-dimensional, homogeneous and isotropic
	magnetohydrodynamic turbulence in the absence of an imposed
	mean magnetic field using the nonperturbative functional
	renormalization group.
	We systematically classify the extended symmetries of the
	Martin-Siggia-Rose-Janssen-de Dominicis action within
	the class of point transformations yielding Ward identities
	with at most linear breaking terms.
	Guided by these identities, we extend the leading-order,
	momentum-dependent truncation of Canet and co-workers to
	magnetohydrodynamics.
	Numerical integration of the resulting flow equations yields
	a strong-coupling fixed point at which the total energy
	spectrum follows the Kolmogorov $-5/3$-law.
	We subsequently introduce a momentum-dependent
	renormalization of the Lorentz and induction vertices
	that preserves ideal total energy and magnetic helicity.
	At this level of truncation the Kolmogorov exponent
	is retained, while the approximate equipartition obtained
	with bare vertices is replaced by a persistent magnetic
	energy excess.
	Finally, we let the two-point kernels and the vertex
	form factor depend on a uniform magnetic field, which resums
	the couplings to the large-scale magnetic field.
	At the fixed point of this closure the total energy spectrum
	follows the new scaling law $p^{-5/3+\delta}$ with
	$\delta\approx0.126$, an exponent between
	the Kolmogorov and the Iroshnikov-Kraichnan value.
	The persistent excess does not survive this resummation,
	and the kinetic and magnetic spectra approach equipartition
	towards small scales.
	These findings suggest that the renormalization of magnetic
	interactions plays a central role.
\end{abstract}

\input{chapters/Introduction}

\input{chapters/Symmetries}
\input{chapters/MomentumResolvingClosure}

\input{chapters/NumericalResults}

\input{chapters/RunningCubicVertices}
\input{chapters/FieldDependentClosure}
\input{chapters/Conclusion}

\pagebreak
\appendix
\input{chapters/Appendix_Symmetries}
\input{chapters/Appendix_Numerics}
\input{chapters/Appendix_FluxNormalization}

\printbibliography

\end{document}

%% file: macros.tex
\newcommand\identity{1\kern-0.25em\text{l}}
\newcommand{\tr}[1]{\mathsf{tr}\left(#1\right)}
\newcommand{\D}{\mathcal{D}}
\newcommand{\pr}{\mathsf{pr}\,}
\newcommand{\EL}{\mathsf{E}}
\newcommand{\Fd}[1]{\mathsf{D}_{#1}}

\DeclareFontFamily{U}{wncy}{}
\DeclareFontShape{U}{wncy}{m}{n}{<->wncyr10}{}
\DeclareSymbolFont{mcy}{U}{wncy}{m}{n}
\DeclareMathSymbol{\Sh}{\mathord}{mcy}{"58}

\usepackage[mathscr]{euscript}

\DeclareSymbolFont{rsfs}{U}{rsfs}{m}{n}
\DeclareSymbolFontAlphabet{\mathscrsfs}{rsfs}

%% file: chapters/Introduction.tex
\section{Introduction}
Magnetohydrodynamics describes the coupled evolution of a conducting fluid
and a permeating magnetic field. Its development was motivated in large part by the origin of astrophysical and planetary magnetic fields. A self-excited magnetic field generated by fluid motion was first proposed by
\cite{Larmor1919}, while \cite{Alfven1942} identified propagating hydromagnetic waves. \cite{Elsasser1950} subsequently formulated the coupled
hydromagnetic equations in variables that reveal their wave-like structure. Today magnetohydrodynamics provides a continuum description of magnetic field generation and turbulent transport in planetary cores, stars, the solar wind, interstellar matter, and magnetically confined plasmas.
At scales large compared with the relevant microscopic scales, the
standard resistive description follows from the low-frequency,
quasineutral limit of Maxwell's equations, together with a simplified Ohm's
law. Neglecting the displacement current, Hall contributions, and electron
inertia eliminates electromagnetic light waves and microscopic plasma
responses while retaining magnetic induction, Lorentz forces, and Alfv\'en
waves. Assuming constant density and incompressibility yields a particularly
tractable model in which the magnetic field is advected and stretched by the
velocity field, while coupling back on the flow through magnetic tension.
Our focus is on three-dimensional homogeneous and isotropic statistics without
an externally imposed mean magnetic field, which would break $O(3)$ invariance.
The present work studies homogeneous and isotropic magnetohydrodynamic turbulence using field-theoretic methods. The governing equations for the Eulerian fluid velocity $\bm{u}$, the pressure $\pi$ and the magnetic field $\bm{b}$ are the momentum and induction equations
\begin{align}
	D_t\bm{u}
	&=-\nabla \pi+\nabla \cdot (\bm{b}\otimes \bm{b})+\nu\Delta\bm{u}+\bm{\xi}_u,\\
	\partial_t\bm{b}
	&=[\bm{b},\bm{u}]+\eta\Delta\bm{b}+\bm{\xi}_b,
\end{align}
and incompressibility constraints
\begin{align}
	\nabla\cdot\bm{u}&=\nabla\cdot\bm{b}=0.
\end{align}
Therein, $\bm{\xi}_i(x,t)$ denote Gaussian random forcings, white in time and spatially correlated $\langle \bm{\xi}_i(x,t)\bm{\xi}_i(x',t') \rangle \sim \delta(t-t') \mathcal{N}_i(x-x')$, $D_t=\partial_t+\bm{u}\cdot \nabla$ is the material derivative, and $[\bm{u},\bm{b}]=(\bm{u}\cdot\nabla)\bm{b}-(\bm{b}\cdot\nabla)\bm{u}$ is the antisymmetric  Lie bracket. The parameters $\nu$ and $\eta$ denote the kinematic fluid viscosity and the magnetic resistivity respectively.
The additional magnetic degree of freedom distinguishes magnetohydrodynamic turbulence from its Navier-Stokes counterpart. In the ideal unforced limit, not only the total energy but also cross helicity
and, for suitable boundary conditions, magnetic helicity are conserved
\begin{align}
 \mathcal E&=\frac12\big\langle|\bm u|^2+|\bm b|^2\big\rangle,
 &H_c&=\langle\bm u\cdot\bm b\rangle,
 &H_m&=\langle\bm a\cdot\bm b\rangle,
 \qquad\bm b=\nabla\times\bm a.
\end{align}
Here the magnetic field is expressed in Alfv\'en-speed units,
$\bm b=\bm B/\sqrt{\mu_0\rho}$, and the pressure $\pi$ absorbs the
magnetic-pressure contribution. Energy can be exchanged between the kinetic
and magnetic sectors without changing total energy. In contrast to energy transport in Navier-Stokes turbulence, conservation of
magnetic helicity permits an inverse transfer towards larger scales in
helically driven flows \cite{Frisch1975}.
The Iroshnikov-Kraichnan phenomenology
\cite{Iroshnikov1964,Kraichnan1965}, predicts the total shell-integrated
energy spectrum $E(k)\sim(\varepsilon_{\mathcal E}b_{<})^{1/2}k^{-3/2}$ for weak,
randomly accumulated distortions in a characteristic large-scale magnetic
field $b_{<}$. A strong, local cascade instead suggests the Kolmogorov form
$E(k)\sim\varepsilon_{\mathcal E}^{2/3}k^{-5/3}$. The closures of the present work yield either this form or an exponent between the two. Local Alfv\'enic
anisotropy provides an additional complication even when the ensemble has
no imposed mean field \cite{GoldreichSridhar1995}.

More firmly than either spectral prediction, there exist exact inertial-range third-order relations
\cite{PolitanoPouquet1998}. With the Elsasser increment
$\delta\bm z^\pm=\bm z^\pm(\bm x+\bm r)-\bm z^\pm(\bm x)$, they read
\begin{align}
 \big\langle\delta z_L^\mp|\delta\bm z^\pm|^2\big\rangle
   &=-\frac43\,\varepsilon^\pm r,
 &\varepsilon^\pm&=\varepsilon_{\mathcal E}\pm\varepsilon_c,
\end{align}
for a stationary inertial range, where $\varepsilon_{\mathcal E}$
and $\varepsilon_c$ denote the energy and cross-helicity fluxes, using the
normalization $\mathcal E^\pm=\langle|\bm z^\pm|^2\rangle/2=\mathcal E\pm H_c$.
These laws constrain the mixed third-order fluxes but do not by themselves
fix the second-order spectral exponent.
\par\medskip

For the study of scale-invariant statistics of homogeneous isotropic turbulence, the re-formulation of the stochastically forced Navier-Stokes equations in terms of an equivalent path integral representation has turned out to be most convenient when paired with the application of the functional renormalization group.
For stochastic differential equations with Gaussian noise, and time-ordering in the Ito-sense, the Martin-Siggia-Rose-Janssen-de~Dominicis construction can be used to represent statistical averages by a path integral over field- and response field configurations \cite{Martin1973,Janssen1976,DeDominicis1976}. Schematically,
\begin{align} \label{10}
    \mathcal{Z}[J,\overline{J}] = \int \D \phi\,\D [i\overline{\phi}]\,
    \exp\left(-S[\phi,\overline{\phi}]
    + \int_{x,t} J\phi + \overline{J}\,\overline{\phi}\right),
\end{align}
with $\phi=(\bm{u},\bm{b},\pi)$ the physical fields and $\overline{\phi}=(\overline{\bm{u}},\overline{\bm{b}},\overline{\pi},\overline{\sigma})$ the response fields and constraint multipliers.
For the magnetohydrodynamic system above, the corresponding action is
\begin{align}
    S = \int_{x,t} &\; \overline{\bm{u}} \cdot \left( D_t\bm{u} +\nabla \pi-\nabla \cdot (\bm{b}\otimes \bm{b})-\nu\Delta\bm{u} \right) + \nabla \overline{\pi} \cdot \bm{u} \notag\\
    +\int_{x,t} &\; \overline{\bm{b}} \cdot \left(\partial_t\bm{b}
    +[\bm{u},\bm{b}]-\eta\Delta\bm{b} \right) + \nabla \overline{\sigma}\cdot \bm{b}
    - \int_{x,x',t} \left(\overline{\bm{b}}(x') \cdot \mathcal{N}_b \overline{\bm{b}} + \overline{\bm{u}}(x')  \cdot \mathcal{N}_u \overline{\bm{u}}\right) \label{MSRJD_MHD}
\end{align}
The response fields act as Lagrange multipliers enforcing the deterministic equations, while the quadratic terms encode the stochastic forcing.
Path integrals of this type are rarely evaluable in closed form, nor is a regular perturbative expansion \cite{Peskin1995} in powers of a small parameter admissible near a strong-coupling fixed point. This led to the early failure of renormalization group based methods in turbulence theory, requiring unphysical power-law forcing to recover Kolmogorov scaling in the inertial subrange \cite{Forster1977, Yakhot1986}.
The same perturbative and self-consistent renormalization-group methods were applied to magnetohydrodynamics, yielding kinetic and magnetic fixed points, renormalized viscosity and resistivity, and a dynamo by spontaneous symmetry breaking \cite{Fournier1982,Adzhemyan1985,Adzhemyan1987,Camargo1992,Verma2001,Hnatich2001,Berera2001,Hnatic2025}. 
Instead of employing perturbative methods, the present work follows the work of Canet and coworkers reviewed in \cite{Canet2022}, and employs the functional renormalization group to extract the scale-invariant behavior of correlation functions near a fixed point of the governing renormalization group flow. 
Using momentum resolving approximations, critical exponents and the Kolmogorov energy cascade $E(|\bm{p}|) \sim \varepsilon^{2/3} |\bm{p}|^{-5/3}$ were recovered at the fixed point of the flow.
Notably, the fRG reveals not only the shape of the energy cascade but also its amplitude. \cite{Canet2022} reports the Kolmogorov constant $C_K \approx 1.572$.
The functional renormalization group proceeds by introducing an infrared regulator term
\begin{align}
\Delta S_k = \frac{1}{2}\int_{x,x',t} (\bm{\phi}, \overline{\bm{\phi}})' \cdot R_k(x-x') (\bm{\phi}, \overline{\bm{\phi}})^T,
\end{align}
and thus modifies the action $S_k=S+\Delta S_k$. Schematically, $R_k$ acts as a scale-dependent mass for modes with momenta $p\lesssim k$, while leaving modes with $p\gg k$ essentially unchanged. The effective average action $\Gamma_k$ then interpolates between the microscopic action at the ultraviolet scale, $\Gamma_{k=\Lambda}\simeq S$, and the full effective action $\Gamma$ for $k \to 0$.
With the full regulated propagator $G_k=(\Gamma_k^{(2)}+R_k)^{-1}$, the governing Wetterich flow equation reads \cite{Wetterich1993,Dupuis2021}
\begin{align} \label{Wetterich}
    \partial_k \Gamma_k
    &= \frac{1}{2}\,\mathsf{Tr}\left[\left(\Gamma_k^{(2)}+R_k\right)^{-1}\partial_k R_k\right] \notag = \frac{1}{2}\,\mathsf{Tr}\,G_k\,\partial_k R_k.
\end{align}
Its commonly used diagrammatic notation is
\begin{align}
    \partial_k \Gamma_k = \frac{1}{2}\,
    \vcenter{\hbox{%
    \begin{tikzpicture}[scale=0.5, transform shape, baseline=-0.5ex]
    \draw (0,0) circle [radius=0.6];
    \node[draw, cross out, minimum size=12pt, inner sep=0pt] at (0,-0.6) {};
    \end{tikzpicture}}} \; ,
\end{align}
where the line denotes $G_k$ and the crossed insertion denotes $\partial_k R_k$. By taking functional derivative of \eqref{Wetterich}, one finds an infinite tower of equations governing the one-particle irreducible correlation functions $\Gamma^{(n)}_k$. 
To our knowledge, a nonperturbative functional renormalization group fixed point of magnetohydrodynamic turbulence has not been obtained so far.

We construct such a fixed point in three closures of increasing complexity, each of which falls back onto its predecessor in a limit. Section~\ref{Symmetries} classifies the symmetries that constrain them. The leading-order closure of Section~\ref{sec:leading-order-closure} resolves the momentum dependence of the two-point functions and keeps all vertices bare. Section~\ref{sec:running-cubic-vertices} lets the magnetic cubic vertices run with one momentum-dependent form factor, and Section~\ref{sec:field-dependent-closure} lets the two-point kernels and this form factor depend on a uniform magnetic field, which resums the couplings to the large-scale field.

%% file: chapters/Symmetries.tex
\section{Extended Symmetries of the Microscopic Action} \label{Symmetries}
To facilitate a closure of the Wetterich equation \eqref{Wetterich}, it is convenient to restrict ourselves to the subspace of theory-space that is invariant under the symmetries of the microscopic action. That is, to enforce Ward-Identities, which are conserved along the renormalization group flow, exactly. Let the infinitesimal transformation in evolutionary form
\begin{align}
	(\phi,\overline{\phi}) \to (\phi+\varepsilon\delta_Q (\phi),\overline{\phi}+\varepsilon\delta_Q (\overline{\phi})) =(\phi,\overline{\phi})+ \varepsilon Q 	
\end{align}
be a variational symmetry of the Lagrangian, thus leaving it invariant modulo a divergence. Whence, assuming sufficient decay at the boundaries, the variation of the moment generating functional reads
\begin{align}
	0 = \int \D \phi\,\D [i\overline{\phi}]\,
	\left( \mathsf{Tr} \frac{\delta (Q,\overline{Q})}{\delta (\phi,\overline{\phi})} + \int_{x,t} (J,\overline{J}) \cdot Q \right)\exp\left(-S[\phi,\overline{\phi}]
	+ \int_{x,t} J\phi + \overline{J}\,\overline{\phi}\right) = \left\langle\mathsf{Tr} \frac{\delta (Q,\overline{Q})}{\delta (\phi,\overline{\phi})}+\int_{x,t} (J,\overline{J}) \cdot Q \right\rangle
\end{align}
since $\mathcal{Z}[J,\overline{J}]$ is independent of the fields $(\phi,\overline{\phi})$ that are integrated over. Let $(Q,\overline{Q})$ be at most linear in the chosen field-basis, such that we can absorb the field-independent functional determinant into an overall multiplier and we do not obtain anomalous corrections.
Using the Legendre relations, this Ward identity can be reformulated for the effective average action as a first order linear functional equation
\begin{align}
	0=\int_{x,t} \frac{\delta \Gamma}{\delta \langle\phi,\overline{\phi}\rangle}Q[\langle\phi,\overline{\phi}\rangle].
\end{align}
Where we have utilized linearity of the infinitesimal transformations. This identity can often be solved exactly using characteristics and enforced along the flow. Note, however, that we may extend the admissible set of generators to include those which leave the action invariant modulo a term linear in the fields \cite{Canet2015}, resulting in a modified left-hand side $\langle \delta_Q S \rangle$.
Using an extension of standard Lie-group methods (Appendix~\ref{Appendix_Symmetries}), applied to the Euler-Lagrange equations, we may thus find all extended Lie-symmetries that yield such an identity. For the present case, we find mostly well-known relations. In the gauge-unfixed action, $(\phi,\overline{\phi})$ also includes the constraint multipliers $\overline{\pi}$ and $\overline{\sigma}$. We write $e_h$ for the basis element associated with field $h$ and $\delta_Q S$ for the coefficient of $\varepsilon$ in the action variation. All variations hold off shell, modulo boundary terms.
Let $\bm{f}(t)$ be an arbitrary vector function of time. The generalized Galilean transformation \cite{Canet2015} reads
\begin{align}
	Q = -\bm{f}\cdot\nabla(\phi,\overline{\phi}) + \dot{\bm{f}} e_{\bm{u}}
	- (\ddot{\bm{f}}\cdot\bm{x})e_\pi,
	\qquad \delta_Q S = 0.
\end{align}
This includes spatial translations and constant-velocity boosts. The pressure shift cancels the inertial term from the accelerated translation.
Time translations give $Q=\partial_t(\phi,\overline{\phi})$ and $\delta_Q S=0$. Rigid spatial rotations with a constant antisymmetric generator $\bm{\Omega}$ yield
\begin{align}
	Q &= -(\bm{\Omega}\bm{x})\cdot\nabla(\phi,\overline{\phi})
	+ (\bm{\Omega}\bm{u}) e_{\bm{u}} + (\bm{\Omega}\bm{b}) e_{\bm{b}} \quad +(\bm{\Omega}\overline{\bm{u}}) e_{\overline{\bm{u}}}
	+(\bm{\Omega}\overline{\bm{b}}) e_{\overline{\bm{b}}},
	\qquad \delta_Q S=0.
\end{align}
The uniform and rotational shifts of the response field $\overline{\bm{u}}$ are generated by $\bm{f}(t)$ and $\bm{\Omega}(t)$, respectively,
\begin{align}
	Q &= (\bm{f}+\bm{\Omega}\cdot \bm{x})e_{\overline{\bm{u}}}-\bm{u} \cdot(\bm{f}+\bm{\Omega}\cdot \bm{x})e_{\overline{\pi}}, \\
	\delta_Q S &= \int_{x,t} - \bm{u}\cdot(\dot{\bm{f}}+\dot{\bm{\Omega}}\cdot \bm{x})
	-2  \overline{\bm{u}}\cdot(\bm{f}+\bm{\Omega}\cdot \bm{x}) \int_{x'} \mathcal{N}_{u}(x').
\end{align}
The fields acting as Lagrange multipliers $(\pi,\overline{\pi},\overline{\sigma})$ can be shifted independently by arbitrary scalar functions $g^i(x,t)$ of space and time, yielding
\begin{align}\label{gaugshift}
	Q &= g^\pi e_\pi + g^{\overline{\pi}} e_{\overline{\pi}}
	+ g^{\overline{\sigma}} e_{\overline{\sigma}}, \\
	\delta_Q S &= -\int_{x,t} \left(
	g^\pi \nabla\cdot\overline{\bm{u}}
	+ g^{\overline{\pi}} \nabla\cdot\bm{u}
	+ g^{\overline{\sigma}} \nabla\cdot\bm{b}\right) \nonumber.
\end{align}
Finally, let $\lambda(x,t)$ be an arbitrary function of space and time. The compensated gradient shift of the magnetic response field yields the abelian gauge transformation \cite{Cheviakov2014}
\begin{align} \label{gauge}
	Q &= (\nabla\lambda)e_{\overline{\bm{b}}}
	- (\bm{b}\cdot\nabla\lambda)e_{\overline{\pi}}  +\left((\partial_t+\eta\Delta)\lambda+\bm{u}\cdot\nabla\lambda\right)
	e_{\overline{\sigma}},
	\quad \delta_Q S= 0.
\end{align}
Solenoidal magnetic forcing satisfies $\nabla\lambda \in \ker(\mathcal{N}_b)$, whence the variation of the noise term vanishes. The freedom to choose $\lambda$ motivates imposing $\nabla\cdot\overline{\bm b}=0$ as a gauge condition with multiplier $\sigma$, for which an additional arbitrary shift $g^\sigma$ emerges. The gauge transform \eqref{gauge} then obtains a linear breaking 
\begin{align}
	\delta_Q S = -\int_{x,t} \lambda\,\Delta \sigma.
\end{align}
Equivalently, we choose to work in a solenoidal basis for $(\bm{u},\overline{\bm{u}},\bm{b},\overline{\bm{b}})$ directly, since the longitudinal sectors do not renormalize due to \eqref{gaugshift}.
Besides these continuous transformations, the action is invariant under the magnetic reversal $(\bm b,\overline{\bm b})\mapsto-(\bm b,\overline{\bm b})$, with the same sign change of the multipliers of the magnetic constraints, and, for parity-invariant forcing, under spatial reflections. The closures below rely on both, and the magnetic reversal excludes cross helicity.

%% file: chapters/MomentumResolvingClosure.tex
\section{Leading-Order Momentum-resolving closure} \label{sec:leading-order-closure}
We work at zero mean velocity and magnetic field. For each nonzero momentum $\bm{p}$, the propagators and vertices therefore act on the range of
\begin{align} \label{Leray_proj}
 \bm{P}=\identity-\frac{\bm{p} \otimes \bm{p}}{|\bm{p}|^2},
 \qquad p=|\bm{p}|.
\end{align}
Closely following the leading-order truncation of \cite{Canet2016}, we keep the time derivatives and the cubic vertices bare.
In the nonhelical sector with magnetic reversal, the transverse quadratic kernels are diagonal in the field species. We retain their full spatial momentum dependence in four functions, the diffusivities $\nu_k(p)$ and $\eta_k(p)$ and the induced noise kernels $\Sigma^u_k(p)$ and $\Sigma^b_k(p)$.
In the action, $f(p)$ denotes the spatial Fourier multiplier $f\big((-\Delta)^{1/2}\big)$ with symbol $f(p)$. The ansatz for the effective average action restricted to transverse, Leray projected through \eqref{Leray_proj}, fields reads
\begin{align}
 \Gamma_k \simeq \int_{x,t}\Big[&
 \overline{\bm{u}}\cdot\left(D_t\bm{u}-\nabla\cdot(\bm{b}\otimes\bm{b})
 -\nu_k(p)\Delta\bm{u}\right) +\overline{\bm{b}}\cdot\left(\partial_t\bm{b}+[\bm{u},\bm{b}]
 -\eta_k(p)\Delta\bm{b}\right) -\overline{\bm{u}}\cdot\Sigma^u_k(p)\overline{\bm{u}}
 -\overline{\bm{b}}\cdot\Sigma^b_k(p)\overline{\bm{b}}\Big].
 \label{eq:mhd-lo-ansatz}
\end{align}
Note that we use $(\phi, \overline{\phi})$ for the mean fields in the ansatz and the following.
The bare reference has $\nu_k=\nu$, $\eta_k=\eta$ and $\Sigma^a_k=0$ in this convention. The prescribed moving forcing is assigned to the quadratic cutoff, together with the response regulators $R^a_k(p)$. Their scalar transverse amplitudes are
\begin{align}
 \mathcal{N}^u_k(p)&=\frac{8\pi^{3/2}\varepsilon_u}{3k^3}
 \left(\frac{p}{k}\right)^2 e^{-(p/k)^2},
 &\mathcal{N}^b_k(p)&=\chi_k\mathcal{N}^u_k(p),
 &R^a_k(p)&=\alpha\,\nu_*k^2\,\frac{(p/k)^2}{e^{(p/k)^2}-1},
\end{align}
where $\varepsilon_u$ is the velocity energy injection rate and $\chi_k$ is the ratio of magnetic to velocity injection. 
As in \cite{Canet2016}, the regulator scales with the running viscosity $\nu_*=\nu_k(k)$, and its amplitude $\alpha>0$ is a free parameter of the scheme, $\alpha=1$ is used in figures \ref{fig:mhd-rg-evolution} through \ref{fig:mhd-spectral-slopes}. Both field species share the same regulator.
With Fourier convention $\exp(i(\bm{p}\cdot\bm{x}-\omega t))$, set $A_u=p^2\nu_k(p)+R^u_k(p)$, $A_b=p^2\eta_k(p)+R^b_k(p)$ and $D_a=\Sigma^a_k(p)+\mathcal{N}^a_k(p)$ for $a\in \{u,b\}$. The regulated propagator in the velocity pair $(\bm{u},\overline{\bm{u}})$ and the magnetic pair $(\bm{b},\overline{\bm{b}})$ is
\begin{align}
 \bm{G}^{a}_k(\bm{p},\omega)
 &=\bm{P}(\bm{p}) \otimes
 \begin{pmatrix}
  \dfrac{2D_a}{\omega^2+A_a^2} & \dfrac{1}{A_a-i\omega}\\[4pt]
  \dfrac{1}{A_a+i\omega} & 0
 \end{pmatrix}
 = \bm{P}(\bm{p}) \otimes G^{a}_k(\bm{p},\omega).
 \label{eq:mhd-lo-propagator}
\end{align}
The full propagator $\bm{G}_k$ is block diagonal in the two field pairs. Its first leg carries $(\bm{p},\omega)$ while its second carries $(-\bm{p},-\omega)$ as implied by momentum conservation.
We take all momenta incoming and omit the overall momentum and frequency conservation delta functions. Within the following, vertices are evaluated at zero mean fields. For the cubic vertices, we suppress the frequency labels. With $\bm{r}+\bm{p}+\bm{q}=0$, the components before transverse projection follow from \eqref{eq:mhd-lo-ansatz},
\begin{align}
 \frac{\delta^3\Gamma_k}
 {\delta\overline{u}^{\,i}\,\delta u^j\,\delta u^{l}}(\bm{r},\bm{p},\bm{q})
 &=i(q_j\delta_{il}+p_{l}\delta_{ij}), \notag\\
 \frac{\delta^3\Gamma_k}
 {\delta\overline{u}^{\,i}\,\delta b^j\,\delta b^{l}}(\bm{r},\bm{p},\bm{q})
 &=-i\left(
 (p_j+q_j)\delta_{il}+(p_{l}+q_{l})\delta_{ij}\right), \notag\\
 \frac{\delta^3\Gamma_k}
 {\delta\overline{b}^{\,i}\,\delta u^j\,\delta b^{l}}(\bm{r},\bm{p},\bm{q})
 &=i(q_j\delta_{il}-p_{l}\delta_{ij}).
 \label{eq:mhd-lo-vertices}
\end{align}
Differentiating \eqref{Wetterich} twice gives the bubble and the tadpole. With $s=\ln(k/\Lambda)$ and $\int_{\bm{q},\Omega}=\int d^3q\,d\Omega/(2\pi)^4$, the two-point flow reads
\begin{align}
 \partial_s\Gamma_k^{(2)}(\bm{p},\omega)
 &=-\frac12 \tilde\partial_s\mathsf{tr}
 \int_{\bm{q},\Omega}
 \bm{G}_k(\bm{q},\Omega)
 \Gamma_k^{(3)}(-\bm{q},-\bm{p},\bm{q}+\bm{p})
 \bm{G}_k(\bm{q}+\bm{p},\Omega+\omega)
 \Gamma_k^{(3)}(-\bm{q}-\bm{p},\bm{p},\bm{q}) \notag\\
 &\quad+\frac12\tilde\partial_s\mathsf{tr}\int_{\bm{q},\Omega}\bm{G}_k(\bm{q},\Omega)\,\Gamma_k^{(4)}(-\bm{q},-\bm{p},\bm{p},\bm{q}),
 \label{eq:mhd-lo-bubble}
\end{align}
where $\tilde\partial_s$ acts only on the explicit scale dependence of the regulator $\bm R_k$ in the propagators, $\tilde\partial_s\bm G_k=-\bm G_k\,\partial_s\bm R_k\,\bm G_k$. The tadpole vanishes as the truncation does not resolve quartic interactions, and the bubble is evaluated at zero external frequency.
The trace contracts the internal field and transverse vector components, leaving the middle leg of each cubic vertex open. The transverse two-point vertex at zero external frequency is then
\begin{align}
 \Gamma_{k,\perp}^{(2)}(p)
 &=\frac12\tr{\bm{P}\, \Gamma_k^{(2)}(\bm{p},\omega=0) \,\bm{P}},
\end{align}
where the trace is over Cartesian components in each field block. Its scale derivative gives the four flows at fixed $p$,
\begin{align}
 \partial_s\nu_k&=\frac{1}{p^2}\partial_s\Gamma_{k,\perp}^{(\overline{u}u)},&
 \partial_s\eta_k&=\frac{1}{p^2}\partial_s\Gamma_{k,\perp}^{(\overline{b}b)}, \notag\\
 \partial_s\Sigma^u_k&=-\frac12\partial_s\Gamma_{k,\perp}^{(\overline{u}\overline{u})},&
 \partial_s\Sigma^b_k&=-\frac12\partial_s\Gamma_{k,\perp}^{(\overline{b}\overline{b})}.
 \label{ProjectedFlow}
\end{align}
The response projections at $p=0$ are read as limits of the $p^2$ coefficients. 
We use the running viscosity $\nu_*$ and the prescribed noise amplitude $D_*=8\pi^{3/2}\varepsilon_u/(3k^3)$ as reference scales. The dimensionless variables and kernels are
\begin{align}
 \hat{\bm{p}}&=\bm{p}/k,&
 \hat{\omega}&=\omega/(k^2\nu_*),&
 \hat{\Sigma}^a_k(\hat{p})&=\Sigma^a_k(p)/D_*, \notag\\
 \hat{\nu}_k(\hat{p})&=\nu_k(p)/\nu_*,&
 \hat{\eta}_k(\hat{p})&=\eta_k(p)/\nu_*,&&
 \hat{p}=|\hat{\bm{p}}|.
\end{align}
The condition $\hat{\nu}_k(1)=1$ at every scale fixes $\eta_\nu=-\partial_s\ln\nu_*$ through $\partial_s\hat{\nu}_k(1)=0$. At large momentum the kernels approach their bare values $\nu_k\to\nu$, $\eta_k\to\eta$ and $\Sigma^a_k\to0$.

%% file: chapters/NumericalResults.tex
\begin{figure}[htbp]
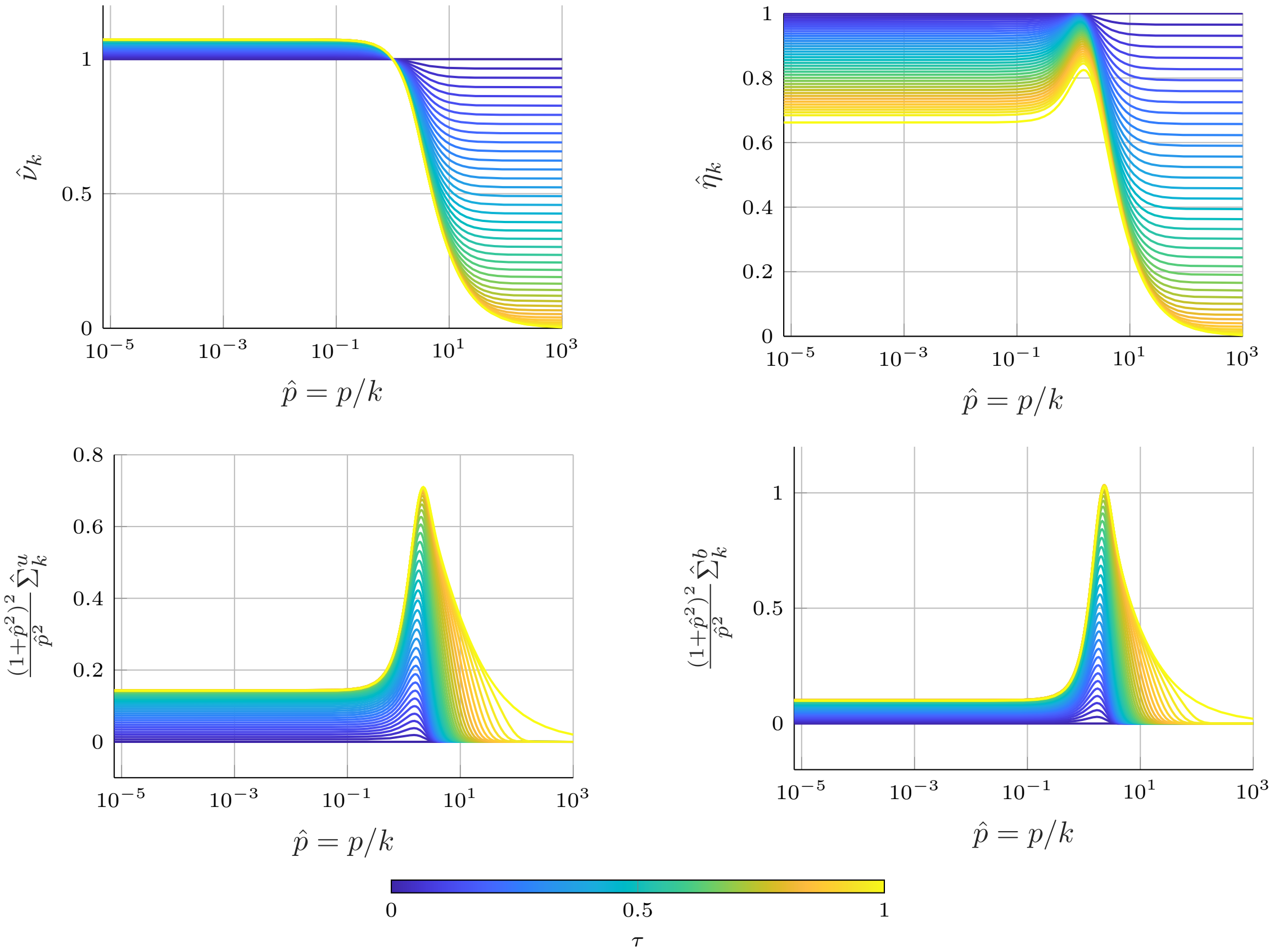

 \centering
 \begin{minipage}{0.5\linewidth}
  \centering
  \input{figures/compact-normalized-s50-20261201/fnu-rg-evolution.tikz}
 \end{minipage}\hfill
 \begin{minipage}{0.5\linewidth}
  \centering
  \input{figures/compact-normalized-s50-20261201/feta-rg-evolution.tikz}
 \end{minipage}
 \par\smallskip
 \begin{minipage}{0.5\linewidth}
  \centering
  \input{figures/compact-normalized-s50-20261201/hU-rg-evolution.tikz}
 \end{minipage}\hfill
 \begin{minipage}{0.5\linewidth}
  \centering
  \input{figures/compact-normalized-s50-20261201/hB-rg-evolution.tikz}
 \end{minipage}
 \par\smallskip
 \pgfplotscolorbarfromname{mhd-profile-change}
 \caption{RG evolution from $s=0$ to $s=-50$ of the dimensionless diffusivities (top) and the induced noise profiles with the momentum envelope factored out (bottom). Colour indicates the arc length $\tau$ of the trajectory in profile space, normalized from $\tau=0$ at $s=0$ to $\tau=1$ at $s=-50$. Lines are equispaced in $\tau$.}
 \label{fig:mhd-rg-evolution}
\end{figure}

Figure \ref{fig:mhd-rg-evolution} shows numerical results for the time-evolution of the projected flow equations \eqref{ProjectedFlow}. The profiles are represented on $N=128$ grid points, and the loop integrals use $n_q=64$ quadrature nodes in the loop momentum $q$ and $n_\varphi=64$ in the polar angle $\varphi$, defined through $\cos\varphi=\bm{p}\cdot\bm{q}/(pq)$.
The numerical setup is outlined in more detail in Appendix~\ref{Appendix_numerics}.

The flow approaches a fixed point. The dimensionless coupling $\hat g_k=D_*/(k\nu_*^3)=8\pi^{3/2}\varepsilon_u/(3k^4\nu_*^3)$ obeys $\partial_s\ln\hat g_k=3\eta_\nu-4$. At $s=-50$, we find $|\eta_\nu-4/3|<10^{-12}$. The turbulent magnetic Prandtl number $\nu_k(p)/\eta_k(p)$ is $1.62$ for $p\ll k$ and $1.27$ at $p=k$, it then tends to unity for $p\gg k$.
We obtain the radial spectral energy densities from the equal-time correlators of the effective action at $s=-50$. Integrating the correlation entry of \eqref{eq:mhd-lo-propagator} over frequency with the cutoff removed, and using $\operatorname{tr}\bm{P}=2$, gives
\begin{align}
 E_u(p)&=\frac{\Sigma^u_k(p)}{2\pi^2\nu_k(p)},&
 E_b(p)&=\frac{\Sigma^b_k(p)}{2\pi^2\eta_k(p)},&
 E_{u+b}(p)&=E_u(p)+E_b(p). \label{eq:mhd-energy-densities}
\end{align}
The forcing $\mathcal N^a_k$ is omitted as well. Like the regulator, it decays as $e^{-p^2/k^2}$ and does not contribute for $p\gg k$, where the constants below are evaluated.
The spectra normalized by the injection rate then are
\begin{align}
 \widehat E_a(\hat p)&=\frac{k^{5/3}E_a(k\hat p)}{\varepsilon_{\mathcal E}^{2/3}},
 \label{eq:mhd-normalized-energy-densities}
\end{align}
where $\varepsilon_{\mathcal E}=\varepsilon_u+\varepsilon_b=\varepsilon_u(1+\chi_k)$ is the total energy injection rate. Figure~\ref{fig:mhd-energy-spectra} shows $\widehat E_a$ and Figure~\ref{fig:mhd-spectral-slopes} shows their logarithmic derivatives with respect to $\hat p$. The ultraviolet inset shows the slopes approaching the Kolmogorov value of $-5/3$.
\begin{figure}[htbp]
 \centering
 \begin{minipage}[t]{0.49\linewidth}
  \vspace{0pt}
  \centering
  \input{figures/compact-normalized-s50-20261201/energy-spectra.tikz}
  \caption{Normalized kinetic, magnetic, and total energy spectra from the effective action at $s=-50$.}
  \label{fig:mhd-energy-spectra}
 \end{minipage}\hfill
 \begin{minipage}[t]{0.49\linewidth}
  \vspace{0pt}
  \centering
  \input{figures/compact-normalized-s50-20261201/spectral-slopes.tikz}
  \caption{Local slopes of the kinetic, magnetic, and total energy spectra at $s=-50$. The inset shows the ultraviolet range. The horizontal guides mark $-5/3$ and $-3/2$.}
  \label{fig:mhd-spectral-slopes}
 \end{minipage}
\end{figure}
In the inertial range we write $E_a(p)=C_K^a\,\varepsilon_{\mathcal E}^{2/3}p^{-5/3}$. As in the Navier-Stokes setting \cite{Canet2016}, the Kolmogorov constants $C_K^a$ fix the constants $C_2^a$ of the longitudinal second-order structure functions,
%
\input{figures/compact-normalized-s50-20261201/kolmogorov-constants.tex}
\begin{align}
	S_2^{a}(r)=4\int_0^\infty dp\,E_a(p)\left(\frac13-\frac{\sin (pr)-pr\cos (pr)}{(pr)^3}\right)
	=C_2^a\,(\varepsilon_{\mathcal E}r)^{2/3}, \quad
	C_2^a=\frac{27}{55}\,\Gamma\!\left(\tfrac13\right)C_K^a\approx1.315\,C_K^a .
\end{align}
The medians of $\hat p^{5/3}\widehat E_a$ over $\KolmogorovBandA$ are $C_K^u=\KolmogorovCu$, $C_K^b=\KolmogorovCb$ and  $C_K^{u+b}=\KolmogorovCub$.
Only the total energy reaches a plateau. The ratio $C_K^u/C_K^b$ is $0.90$ and $0.97$ in the bands $\KolmogorovBandB$ and $\KolmogorovBandA$. At moderate $\hat p$ the magnetic energy dominates and the kinetic spectrum is the shallower one. Direct numerical simulations of forced isotropic magnetohydrodynamic turbulence without mean field show the same ordering, with $E_u(k)/E_b(k)\approx0.5$ \cite{Verma2026}. In the present closure the difference decays, and both components approach equipartition and the $-5/3$ law.
These constants are normalized by the total injected rate $\varepsilon_{\mathcal E}$, which does not reach the inertial range in its entirety. On the modes $p\lesssim k$ the response regulators $R^a_k$ act as a linear friction and remove the rates $\varepsilon^a_R$. The energy flux through momenta $p\gg k$ is therefore (Appendix~\ref{Appendix_flux})
\begin{align}
 \Pi_{\mathcal E}&=\varepsilon_{\mathcal E}-\varepsilon^u_R-\varepsilon^b_R,&
 \frac{\varepsilon^a_R}{\varepsilon_{\mathcal E}}&=\frac{8}{3\sqrt\pi\,(1+\chi_k)}\int_0^\infty d\hat p\;\hat p^2\,\hat R^a_k(\hat p)\,\frac{\hat\Sigma^a_k(\hat p)+\hat{\mathcal N}^a_k(\hat p)}{\hat A_a(\hat p)},
 \label{eq:mhd-friction-loss}
\end{align}
with the non-dimensionalization $\hat R^a_k=R^a_k/(k^2\nu_*)$, $\hat A_a=A_a/(k^2\nu_*)$ and $\hat{\mathcal N}^a_k=\mathcal N^a_k/D_*$. The Kolmogorov amplitude refers to this flux, whence
\begin{align}
 C^a_{K,\Pi}&=\left(\frac{\varepsilon_{\mathcal E}}{\Pi_{\mathcal E}}\right)^{2/3}C_K^a,&
 C^a_{2,\Pi}&=\left(\frac{\varepsilon_{\mathcal E}}{\Pi_{\mathcal E}}\right)^{2/3}C_2^a .
 \label{eq:mhd-flux-constants}
\end{align}
At the fixed point, the regulators remove the fraction $\varepsilon^u_R/\varepsilon_{\mathcal E}=0.121$ and $\varepsilon^b_R/\varepsilon_{\mathcal E}=0.141$ from the total energy injection. Thus, $\Pi_{\mathcal E}=0.738\,\varepsilon_{\mathcal E}$. This gives the total Kolmogorov constant $C^{u+b}_{K,\Pi}=1.325$ and $C^{u+b}_{2,\Pi}=1.742$.

In Kolmogorov units the regulator amplitude $\alpha$ reads $\mu=R^u_k(0)/(\varepsilon_{\mathcal E}k^2)^{1/3}$, which equals $0.426$ for $\alpha=1$. Table~\ref{tab:mhd-regulator} lists the fixed points for $10^{-3}\leq\alpha\leq24$.
The total spectrum retains the slope $-5/3$ to four digits. The friction loss is a property of the regulated dynamics, so $C^{u+b}_K$ depends on the regulator even in the exact theory. There, $C^{u+b}_{K,\Pi}$ is supposed to be independent of the regulator, provided the inertial range dynamics are independent of the large scales. Within the truncation it is not, see Table~\ref{tab:mhd-regulator}.
By the principle of minimal sensitivity \cite{Stevenson1981,Canet2003}, the stationary values $C^{u+b}_{K,\Pi}\approx1.41$ and $C^{u+b}_{2,\Pi}\approx1.85$ are the estimates least sensitive to the regulator amplitude and the most trustworthy predictions of the present truncation.
\begin{table}[htbp]
 \centering
 \caption{Fixed points for different regulator amplitudes $\alpha$. Constants are band medians over $\KolmogorovBandA$ at $s=-30$.}
 \label{tab:mhd-regulator}
 \begin{tabular}{rrrrrr}
  \hline
  $\alpha$ & $\mu$ & $\hat g_*$ & $\varepsilon_R/\varepsilon_{\mathcal E}$ & $C^{u+b}_K$ & $C^{u+b}_{K,\Pi}$\\
  \hline
  $0.001$  & $0.001$ & $26.9$ & $0.001$ & $1.026$ & $1.026$ \\
  $0.1$  & $0.058$ & $37.89$ & $0.055$ & $1.092$ & $1.134$ \\
  $0.3$ & $0.156$ & $52.60$ & $0.127$ & $1.115$ & $1.220$ \\
  $1$  & $0.426$ & $96.21$ & $0.262$ & $1.082$ & $1.325$ \\
  $3$  & $0.987$ & $208.8$ & $0.425$ & $0.963$ & $1.392$ \\
  $6$  & $1.628$ & $371.9$ & $0.532$ & $0.847$ & $1.406$ \\
  $12$  & $2.641$ & $696.5$ & $0.635$ & $0.713$ & $1.395$ \\
  $24$  & $4.236$ & $1351$ & $0.725$ & $0.576$ & $1.363$ \\
  \hline
 \end{tabular}
\end{table}

%% file: figures/compact-normalized-s50-20261201/kolmogorov-constants.tex
\providecommand{\KolmogorovBand}{256\leq\hat p\leq 1024}
\providecommand{\KolmogorovCu}{0.532}
\providecommand{\KolmogorovCb}{0.550}
\providecommand{\KolmogorovCub}{1.082}
\providecommand{\KolmogorovBandA}{256\leq\hat p\leq 1024}
\providecommand{\KolmogorovCuA}{0.532}
\providecommand{\KolmogorovCbA}{0.550}
\providecommand{\KolmogorovCubA}{1.082}
\providecommand{\KolmogorovBandB}{16\leq\hat p\leq 64}
\providecommand{\KolmogorovCuB}{0.514}
\providecommand{\KolmogorovCbB}{0.569}
\providecommand{\KolmogorovCubB}{1.082}
\providecommand{\KolmogorovBandC}{4096\leq\hat p\leq 16384}
\providecommand{\KolmogorovCuC}{0.538}
\providecommand{\KolmogorovCbC}{0.544}
\providecommand{\KolmogorovCubC}{1.082}
\providecommand{\KolmogorovCtwoub}{1.423}

%% file: chapters/RunningCubicVertices.tex
\section{Running Cubic Vertices} \label{sec:running-cubic-vertices}
The leading-order closure \eqref{eq:mhd-lo-ansatz} keeps all cubic vertices bare. Its smallest extension lets the two magnetic cubic vertices run with one scale- and momentum-dependent form factor $\ell_k(p)$,
\begin{align}
 \Gamma_k \simeq \int_{x,t}\Big[&
 \overline{\bm{u}}\cdot\left(D_t\bm{u}-\ell_k(p)\,\nabla\cdot(\bm{b}\otimes\bm{b})
 -\nu_k(p)\Delta\bm{u}\right) +\overline{\bm{b}}\cdot\left(\partial_t\bm{b}+[\ell_k(p)\bm{u},\bm{b}]
 -\eta_k(p)\Delta\bm{b}\right) \notag\\
 &-\overline{\bm{u}}\cdot\Sigma^u_k(p)\overline{\bm{u}}
 -\overline{\bm{b}}\cdot\Sigma^b_k(p)\overline{\bm{b}}\Big].
 \label{eq:mhd-rcv-ansatz}
\end{align}
As in \eqref{eq:mhd-lo-ansatz}, $\ell_k(p)$ denotes the Fourier multiplier $\ell_k\big((-\Delta)^{1/2}\big)$ with symbol $\ell_k(p)$. With the conventions of \eqref{eq:mhd-lo-vertices}, the two magnetic vertices become
\begin{align}
 \frac{\delta^3\Gamma_k}
 {\delta\overline{u}^{\,i}\,\delta b^j\,\delta b^{l}}(\bm{r},\bm{p},\bm{q})
 &=-i\,\ell_k(r)\left(
 (p_j+q_j)\delta_{il}+(p_{l}+q_{l})\delta_{ij}\right), \notag\\
 \frac{\delta^3\Gamma_k}
 {\delta\overline{b}^{\,i}\,\delta u^j\,\delta b^{l}}(\bm{r},\bm{p},\bm{q})
 &=i\,\ell_k(p)\,(q_j\delta_{il}-p_{l}\delta_{ij}),
 \label{eq:mhd-rcv-vertices}
\end{align}
and the advective vertex stays bare. The placement of $\ell_k$ in \eqref{eq:mhd-rcv-ansatz} is compatible with the symmetries, and letting the same multiplier act on the Lorentz force and on the velocity in the electromotive force keeps the cubic terms energy conserving.
The induction term remains a curl, so the magnetic helicity is conserved and the gauge symmetry \eqref{gauge} is kept. Galilean invariance requires $\ell_k(0)=1$ at every scale.

The flow of $\ell_k$ uses a projection of the flow of $\Gamma^{(3)}_k$ at a zero-momentum magnetic leg, that is at a derivative with respect to a uniform background $\bm b_<$. Two components of the cubic vertices survive this limit, and supply two projections
\begin{align}
 \ell_{L,k}(p)&=\frac{i}{2p^2}\,p_{l}\,\tr{\bm P(\bm p)\,
 \frac{\delta^3\Gamma_k}{\delta\overline{\bm u}\,\delta\bm b\,\delta b^{l}}(-\bm p,\bm p,0)},&
 \ell_{S,k}(p)&=\frac{i}{2p^2}\,p_{l}\,\tr{\bm P(\bm p)\,
 \frac{\delta^3\Gamma_k}{\delta\overline{\bm b}\,\delta\bm u\,\delta b^{l}}(-\bm p,\bm p,0)},
 \label{eq:mhd-rcv-projections}
\end{align}
where the trace runs over the Cartesian indices of the two hard legs. Linearizing the dynamics generated by $\Gamma_k$ about $\bm b_<$ and dropping dissipation and noise, the transverse modes obey
\begin{align}
 \partial_t\bm u(\bm p)&=i(\bm p\cdot\bm b_<)\,\ell_{L,k}(p)\,\bm b(\bm p),&
 \partial_t\bm b(\bm p)&=i(\bm p\cdot\bm b_<)\,\ell_{S,k}(p)\,\bm u(\bm p),
 \label{eq:mhd-rcv-alfven}
\end{align}
and therefore
\begin{align}
 \frac12\frac{d}{dt}\left(|\bm u(\bm p)|^2+|\bm b(\bm p)|^2\right)
 &=-(\bm p\cdot\bm b_<)\left(\ell_{L,k}-\ell_{S,k}\right)\operatorname{Im}\left(\bm u^*(\bm p)\cdot\bm b(\bm p)\right),&
 \omega^2&=(\bm p\cdot\bm b_<)^2\,\ell_{L,k}(p)\,\ell_{S,k}(p).
 \label{eq:mhd-rcv-alfven-energy}
\end{align}
In the ansatz \eqref{eq:mhd-rcv-ansatz} both projections equal $\ell_k$, for which the right-hand side vanishes. The flows of the two projections differ, however, and a single form factor cannot follow both. Galilean invariance makes the flow of the induction projection vanish at $p=0$, while the flow of the Lorentz projection does not. We evolve
\begin{align}
 \partial_s\hat\ell_k=(1-\theta)\,\partial_s\hat\ell_{S,k}+\theta\left(\partial_s\hat\ell_{L,k}-\hat\ell_k\,\partial_s\hat\ell_{L,k}\big|_{\hat p=0}\right),\qquad 0\le\theta\le1,
 \label{eq:mhd-rcv-theta}
\end{align}
where $\partial_s\hat\ell_{X,k}$ is the flow of the projection \eqref{eq:mhd-rcv-projections} at fixed $\hat p$. The subtraction keeps $\hat\ell_k(0)=1$ for every $\theta$. We use $\theta=0$ and take the spread over $0\le\theta\le1$ as an estimate of the truncation error.
We integrate the flow from $s=0$ to $s=-50$ with the settings of Fig.~\ref{fig:mhd-rg-evolution} and the one-loop initial values of Appendix~\ref{Appendix_numerics}, now including $\hat\ell_\Lambda$. Since the form factor has no prescribed ultraviolet value, we use the outflow grid detailed in Appendix~\ref{Appendix_numerics}. Figure~\ref{fig:mhd-rcv-ell-evolution} shows the evolution of $\hat\ell_k$. For $\theta=0$, the form factor decays approximately as $\hat\ell_*\propto\hat p^{-1/3}$, with local exponents between $-0.34$ and $-0.33$ for $10^2\le\hat p\le10^6$, and as $\hat p^{-0.47}$ for $\theta=1$.
At $\alpha=1$, the running vertices lower $\hat g_*$ from $96.21$ to $65.91$. The total spectrum keeps the slope $-5/3$, and $C^{u+b}_K$ changes from $1.082$ to $1.087$.
We repeat the regulator sweep of Table~\ref{tab:mhd-regulator} and for $\alpha\ge0.3$ the flow reaches a fixed point, listed in Table~\ref{tab:mhd-rcv-regulator}. For weaker regulators no fixed point is reached by $s=-30$.
For $\mu\gtrsim0.5$, the friction loss and $C^{u+b}_K$ are close to those of the fixed vertex, while $C^{u+b}_{K,\Pi}$ is larger by up to $4\%$. We estimate the stationary values $C^{u+b}_{K,\Pi}=1.430$ at $\mu=1.58$ and $C^{u+b}_{2,\Pi}=1.879$ for $\theta=0$, and $C^{u+b}_{K,\Pi}=1.440$ at $\mu=1.53$ and $C^{u+b}_{2,\Pi}=1.892$ for $\theta=1$. 
The partition of energy changes qualitatively when introducing the running $\ell_k$. For the fixed vertex, $C^u_K/C^b_K$ approaches unity in the band $16\le\hat p \le16384$, while it levels off at $0.67$-$0.70$ for $\theta=0$ and at $0.62$-$0.63$ for $\theta=1$. 
Instead evolving $\hat\ell_{L,k}$ and $\hat\ell_{S,k}$ separately, lowers it further to $0.56$ and $C^{u+b}_K$ by $1\%$. 
Both components then follow the $-5/3$ law with a magnetic excess, closer to the ratio $E_u/E_b\approx0.5$ found in direct numerical simulations \cite{Verma2026}.
This persistent excess is tied to field-independent kernels and decays again in the closure of Section~\ref{sec:field-dependent-closure}.

\begin{figure}[htbp]
 \centering
 \begin{minipage}{0.5\linewidth}
  \centering
  \input{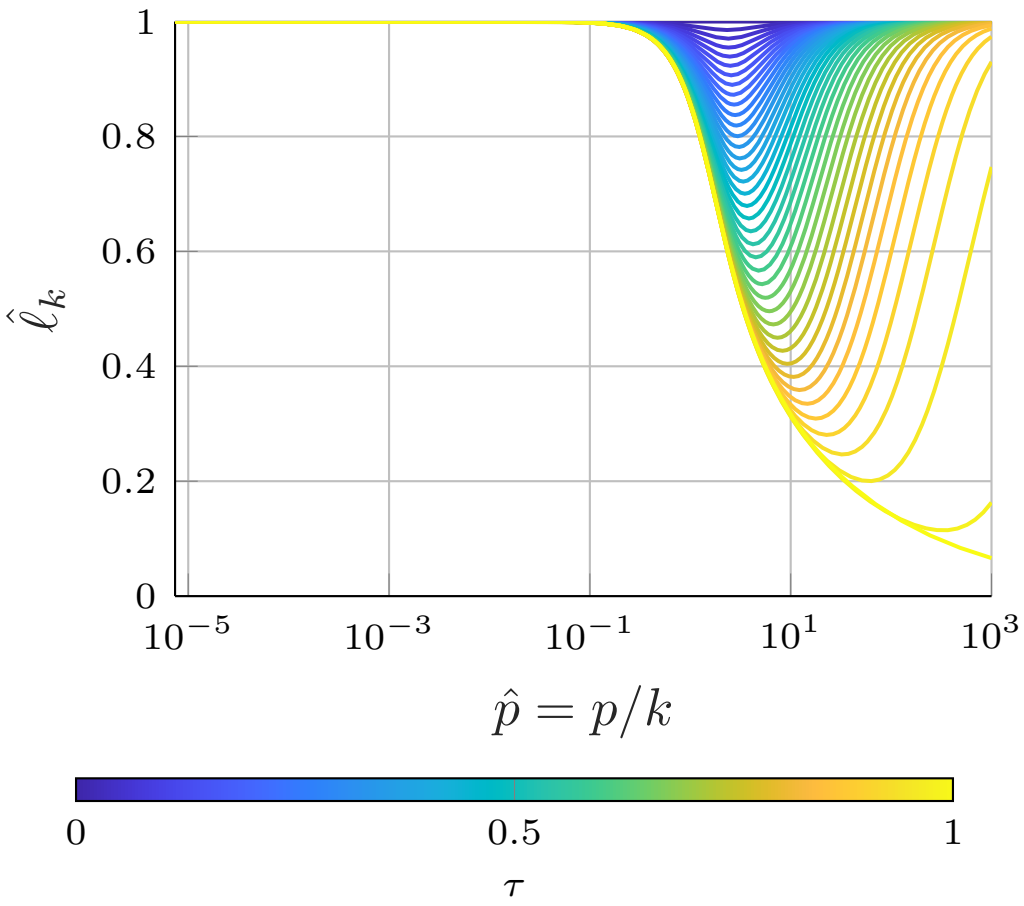}
 \end{minipage}
 \par\smallskip
 \pgfplotscolorbarfromname{mhd-profile-change}
 \caption{RG evolution of the form factor $\hat\ell_k$ from $s=0$ to $s=-50$ for $\theta=0$ and $\alpha=1$. Colour indicates the arc length $\tau$ of the trajectory in profile space, as in Fig.~\ref{fig:mhd-rg-evolution}.}
 \label{fig:mhd-rcv-ell-evolution}
\end{figure}
\begin{table}[htbp]
 \centering
 \caption{Fixed points of the running cubic vertices for different regulator amplitudes $\alpha$, $\theta=0$, evaluated as in Table~\ref{tab:mhd-regulator}. Band medians over $256\le\hat p\le1024$ at $s=-30$. The last column gives $C^{u+b}_{K,\Pi}$ for $\theta=1$ at the same $\alpha$.}
 \label{tab:mhd-rcv-regulator}
 \begin{tabular}{rrrrrrrr}
  \hline
  $\alpha$ & $\mu$ & $\hat g_*$ & $\varepsilon_R/\varepsilon_{\mathcal E}$ & $C^{u+b}_K$ & $C^{u+b}_{K,\Pi}$ & $C^u_K/C^b_K$ & $C^{u+b}_{K,\Pi}\big|_{\theta=1}$\\
  \hline
  $0.3$ & $0.195$ & $27.24$ & $0.163$ & $1.164$ & $1.311$ & $0.701$ & -- \\
  $1$ & $0.483$ & $65.91$ & $0.297$ & $1.087$ & $1.374$ & $0.673$ & $1.395$ \\
  $3$ & $1.092$ & $153.9$ & $0.458$ & $0.946$ & $1.423$ & $0.668$ & $1.436$ \\
  $6$ & $1.792$ & $278.7$ & $0.564$ & $0.822$ & $1.429$ & $0.669$ & $1.438$ \\
  $12$ & $2.905$ & $523.1$ & $0.663$ & $0.684$ & $1.412$ & $0.672$ & $1.418$ \\
  $24$ & $4.673$ & $1006$ & $0.750$ & $0.546$ & $1.374$ & $0.675$ & -- \\
  \hline
 \end{tabular}
\end{table}

%% file: chapters/FieldDependentClosure.tex
\section{Mean-Field Resolving Closure} \label{sec:field-dependent-closure}
In the preceding closures the large-scale magnetic field acts on the hard modes only through the cubic vertices, while the polynomial couplings of higher order in this field, the vertex functions with $n\ge2$ magnetic legs at zero momentum and frequency, are neglected. As it turns out, these are not small, so that no truncation in powers of the field is controlled. We therefore resum them by letting the kernels of \eqref{eq:mhd-lo-ansatz} and the form factor $\ell_k$ of \eqref{eq:mhd-rcv-ansatz} depend on a uniform magnetic field.

We evaluate the two-point functions at a uniform, static mean field $\bm b$; without sources $\langle\bm b\rangle=0$, so the physical two-point functions are those at $\bm b=0$. On such a field $\Gamma^{(2)}_k(\bm p,\omega;\bm b)$ remains diagonal in momentum and frequency, and its flow is \eqref{eq:mhd-lo-bubble} with every object evaluated at $\bm b$. At tree level the Elsasser fields $\bm z^\pm=\bm u\pm\bm b$ feel a uniform field only through the shifted frequency $\omega\pm\bm p\cdot\bm b$. In a loop the two lines carry different shifts, with the mismatch $2\,\bm q\cdot\bm b$, which is the origin of the field dependence.

For given $\bm p$ and $\bm b$ let $b_\parallel=\bm p\cdot\bm b/p$, $\bm b_\perp=\bm P\,\bm b$, $b_\perp=|\bm b_\perp|$, $\bm P_c=\bm b_\perp\otimes\bm b_\perp/b_\perp^2$ and $\bm P_n=\bm P-\bm P_c$, the transverse projectors within and normal to the plane of $\bm p$ and $\bm b$. The reflection through the plane of $\bm p$ and $\bm b$, combined with magnetic reversal, leaves the components of all four fields along $\bm P_c$ invariant while those along $\bm P_n$ change sign. Hence the two polarizations $\iota\in\{n,c\}$ decouple, and each kernel $X\in\{\nu,\eta,\Sigma^u,\Sigma^b\}$ takes the form
\begin{align}
	\bm X_k(\bm p,\bm b)=X^n_k\bm P_n+X^c_k\bm P_c=X^n_k\bm P+X^{cn}_k\,\bm b_\perp\otimes\bm b_\perp,
\end{align}
with scalars even in $b_\parallel$ and $b_\perp$.
Regularity at $b_\perp=0$, where the polarizations cannot be distinguished, requires $X^{cn}_k=(X^c_k-X^n_k)/b_\perp^2$ to be regular. The physical kernels are $X_k(p)=X^n_k(p;0)=X^c_k(p;0)$.

A symbol $F(\bm p,\bm b)$ that depends on $p^2$, $(\bm p\cdot\bm b)^2$ and $\bm b\cdot\bm b$ acts on a response field $\overline\phi$ in a field configuration $\bm b(\bm x,t)$ as
\begin{align}
 \big(F(\bm p,\bm b)\,\overline\phi\big)(\bm x)=\int\frac{d^3p}{(2\pi)^3}\,e^{i\bm p\cdot\bm x}\,F\big(\bm p,\bm b(\bm x)\big)\,\overline\phi(\bm p),
 \label{eq:mhd-fd-ordered-symbol}
\end{align}
that is, with all field factors to the left of all derivatives, which act on the response field only. With the strain rates $\bm d=\tfrac12\big(\nabla\bm u+(\nabla\bm u)^{T}\big)$ and $\overline{\bm d}=\tfrac12\big(\nabla\overline{\bm u}+(\nabla\overline{\bm u})^{T}\big)$, transverse fields obey
\begin{align}
	-\int\overline{\bm u}\cdot f(p)\Delta\bm u=\int2\,\bm d:\big(f(p)\,\overline{\bm d}\big) \quad \text{and} \quad -\int\overline{\bm b}\cdot f(p)\Delta\bm b=\int(\nabla\times\bm b)\cdot\big(f(p)\nabla\times\overline{\bm b}\big).
\end{align}
In these forms we make the kernels field dependent. Up to total derivatives, the magnetic cubic terms of \eqref{eq:mhd-lo-ansatz} are $-\overline{\bm u}\cdot\nabla\cdot(\bm b\otimes\bm b)=(\nabla\times\bm b)\cdot(\overline{\bm u}\times\bm b)$ and $\overline{\bm b}\cdot[\bm u,\bm b]=-(\nabla\times\overline{\bm b})\cdot(\bm u\times\bm b)$ for transverse fields. We dress them with one form factor $\ell_k(\bm p,\bm b)$, as in \eqref{eq:mhd-rcv-ansatz}, and keep the time derivatives and the advective term bare,
\begin{align}
 \Gamma_k \simeq \int_{x,t}\Big[
 \overline{\bm u}\cdot D_t\bm{u}
 +\overline{\bm b}\cdot\partial_t\bm{b}
 {}+(\nabla\times\bm b)\cdot\big((\ell_k\overline{\bm u})\times\bm b\big)
 -(\nabla\times\overline{\bm b})\cdot\big((\ell_k\bm u)\times\bm b\big)
 +\mathcal V^u_k+\mathcal V^b_k-\mathcal W^u_k-\mathcal W^b_k\Big],
 \label{eq:mhd-fd-ansatz}
\end{align}
\begin{align}
 \mathcal V^u_k&=2\,\bm d:\big(\nu^n_k\,\overline{\bm d}\big)+2\,b_j(\partial_mu_j)\,b_l\,\big(\nu^{cn}_k\,\overline{\bm d}\big)_{ml},&
 \mathcal W^u_k&=2\,\overline{\bm d}:\big(\check\Sigma^u_{1,k}\,\overline{\bm d}\big)+4\,b_j\,\overline d_{mj}\;b_l\,\big(\check\Sigma^u_{2,k}\,\overline{\bm d}\big)_{ml},\notag\\
 \mathcal V^b_k&=(\nabla\times\bm b)\cdot\big(\eta^c_k\,\nabla\times\overline{\bm b}\big)-(\bm b\cdot\nabla\times\bm b)\;\bm b\cdot\big(\eta^{cn}_k\,\nabla\times\overline{\bm b}\big),&
 \mathcal W^b_k&=(\nabla\times\overline{\bm b})\cdot\big(\check\Sigma^b_{1,k}\,\nabla\times\overline{\bm b}\big)-(\bm b\cdot\nabla\times\overline{\bm b})\;\bm b\cdot\big(\check\Sigma^b_{2,k}\,\nabla\times\overline{\bm b}\big).
 \notag
\end{align}
The eight symbols act by \eqref{eq:mhd-fd-ordered-symbol} on the response field to their right, and the form factor acts in the same way on $\overline{\bm u}$ in the Lorentz term and on $\bm u$ in the induction term. The four terms are a field-dependent eddy viscosity, eddy resistivity, random stress and random electromotive force. Their polarization kernels are
\begin{align}
 \nu^c_k&=\nu^n_k+b_\perp^2\,\nu^{cn}_k,&
 \Sigma^{u,n}_k&=p^2\,\check\Sigma^u_{1,k}+(\bm p\cdot\bm b)^2\,\check\Sigma^u_{2,k},&
 \Sigma^{u,c}_k&=p^2\big(\check\Sigma^u_{1,k}+(\bm b\cdot\bm b)\,\check\Sigma^u_{2,k}\big),\notag\\
 \eta^n_k&=\eta^c_k-b_\perp^2\,\eta^{cn}_k,&
 \Sigma^{b,c}_k&=p^2\,\check\Sigma^b_{1,k},&
 \Sigma^{b,n}_k&=p^2\big(\check\Sigma^b_{1,k}-b_\perp^2\,\check\Sigma^b_{2,k}\big),
 \label{eq:mhd-fd-polarization}
\end{align}
and they enter $A^\iota_a$ and $D^\iota_a$ as the kernels enter $A_a$ and $D_a$ in \eqref{eq:mhd-lo-propagator}. For field-independent symbols with $\nu^{cn}_k=\eta^{cn}_k=\check\Sigma^a_{2,k}=0$, $\nu^n_k=\nu_k(p)$, $\eta^c_k=\eta_k(p)$ and $\check\Sigma^a_{1,k}=p^{-2}\Sigma^a_k(p)$, ansatz \eqref{eq:mhd-fd-ansatz} reduces to \eqref{eq:mhd-rcv-ansatz} on transverse fields, and for $\ell_k=1$ to \eqref{eq:mhd-lo-ansatz}.
The response fields enter the kernel terms through $\overline{\bm d}$ and $\nabla\times\overline{\bm b}$ and the velocity through $\nabla\bm u$, as the uniform and rotational shifts of $\overline{\bm u}$, the gauge transformation \eqref{gauge} and the generalized Galilean transformation require. For the dressed cubic terms the same identities require $\ell_k(0,\bm b)=1$ for all $\bm b$, which extends the condition $\ell_k(0)=1$ of Section~\ref{sec:running-cubic-vertices}.
The dependence of the kernels on $\bm b$ is treated as in a local potential, while their dependence on the momenta of the fluctuation legs is kept in full. This is the approximation of \cite{BMW2006}, applied to the magnetic legs of the four kernels and of the form factor.

On a uniform field the ansatz gives, per polarization and in the order $(\bm u,\bm b\,|\,\overline{\bm u},\overline{\bm b})$,
\begin{align}
 \Gamma^{(2),\iota}_k+\bm R_k=\begin{pmatrix}0&L^{\iota\dagger}\\L^\iota&-2\bm D^\iota\end{pmatrix},\qquad
 L^\iota=\begin{pmatrix}A^\iota_u-i\omega&-i\,\omega_A\\-i\,\omega_A&A^\iota_b-i\omega\end{pmatrix},\qquad
 \bm G^\iota_k=\begin{pmatrix}(L^\iota)^{-1}\,2\bm D^\iota\,(L^\iota)^{-\dagger}&(L^\iota)^{-1}\\(L^\iota)^{-\dagger}&0\end{pmatrix},
 \label{eq:mhd-fd-propagator}
\end{align}
with $\bm D^\iota=\mathrm{diag}(D^\iota_u,D^\iota_b)$, the Alfv\'en frequency $\omega_A(\bm p,\bm b)=(\bm p\cdot\bm b)\,\ell_k(\bm p,\bm b)$ and $\bm G_k=\sum_\iota\bm P_\iota\otimes\bm G^\iota_k$. The symmetries allow different mixed entries $-i(\bm p\cdot\bm b)\,\ell^\iota_{L}$ and $-i(\bm p\cdot\bm b)\,\ell^\iota_{S}$ for the two polarizations, equal to the projections \eqref{eq:mhd-rcv-projections} at $\bm b=0$, and a mixed noise odd in $\bm p\cdot\bm b$.
For $|\omega_A|>\tfrac12|A^\iota_u-A^\iota_b|$ the eigenvalues of $L^\iota+i\omega$ form a complex pair, a damped Alfv\'en wave with damping $\tfrac12(A^\iota_u+A^\iota_b)$. The frequency integral of the bubble is evaluated in closed form. With the correlation block split as $\bm C^\iota(L^\iota)^{-\dagger}+(L^\iota)^{-1}\bm C^\iota$, where $\bm A^\iota\bm C^\iota+\bm C^\iota\bm A^{\iota\dagger}=2\bm D^\iota$ and $\bm A^\iota=L^\iota+i\omega$, each term reduces to a Sylvester equation for $2\times2$ matrices.

Both cubic and quartic vertices are generated by the ansatz, whence the tadpole of \eqref{eq:mhd-lo-bubble} no longer vanishes.
Of its closed loops only the one with two magnetic legs contributes to the flow of the kernels and of the induction entry, while the others vanish by causality or by parity in the loop momentum, or they feed only the Lorentz entry.
Its vertex does not depend on the loop momentum, since the field enters the kernel terms and the form factor without derivatives. Hence, at fixed $\bm p$ and $\bm b$,
\begin{align}
 \partial_s\bm X_k(\bm p,\bm b)=\mathcal B_X(\bm p,\bm b)-\Xi_{lm}(\bm b)\,\frac{\partial^2\bm X_k(\bm p,\bm b)}{\partial b_l\,\partial b_m},\qquad
 \Xi_{lm}(\bm b)=-\frac12\,\tilde\partial_s\int_{\bm q,\Omega}G^{\,b_lb_m}_k(\bm q,\Omega;\bm b),
 \label{eq:mhd-fd-flow}
\end{align}
\begin{align}
 \partial_s\omega_A(\bm p,\bm b)=(\bm p\cdot\bm b)\,\mathcal B_\ell(\bm p,\bm b)-\Xi_{lm}(\bm b)\,\frac{\partial^2\omega_A(\bm p,\bm b)}{\partial b_l\,\partial b_m},
 \label{eq:mhd-fd-flow-ell}
\end{align}
where $\mathcal B_X$ is the projected bubble \eqref{eq:mhd-fd-onshell}, $\mathcal B_\ell$ that of the form factor, \eqref{eq:mhd-fd-ell-projection}, and $G^{\,b_lb_m}_k$ is the magnetic correlation entry of $\bm G_k$. The tadpole is a diffusion in field space, whose tensor $\Xi$ has one eigenvalue $\Xi_\parallel$ along $\bm b$ and a double eigenvalue $\Xi_\perp$ across $\bm b$. The bubble contains the kernels and the form factor and, through the new vertices, their first derivatives with respect to $\bm b$. At $\bm b=0$, \eqref{eq:mhd-fd-flow} is the flow of the kernels in Section~\ref{sec:running-cubic-vertices}, with the form factor $\ell_k(p;0)$ and with the single additional term $-\Xi(0)\,\Delta_{\bm b}\bm X_k$.

The kernels do not depend on frequency, so the external frequency at which the flow is read off is part of the truncation. Let $\mathcal B^{(\overline\phi\phi)}$ and $\mathcal B^{(\overline\phi\,\overline\phi)}$ be the bubble of \eqref{eq:mhd-lo-bubble} in the response and in the noise block, as $2\times2$ matrices in the species for each polarization. We read all blocks on the shell $\omega=-\omega_A(\bm p,\bm b)$ of $\bm z^+$ in the ansatz itself, which by reality and parity is equivalent to the shell of $\bm z^-$ and at $\bm b=0$ reduces to \eqref{ProjectedFlow},
\begin{align}
 p^2\mathcal B_\nu&=\mathfrak{R}\Big[\mathcal B^{(\overline uu)}+\tfrac12\big(\mathcal B^{(\overline ub)}+\mathcal B^{(\overline bu)}\big)\Big],&
 \mathcal B_{\Sigma^u}&=-\tfrac12\mathfrak{R}\Big[\mathcal B^{(\overline u\,\overline u)}+\tfrac12\big(\mathcal B^{(\overline u\,\overline b)}+\mathcal B^{(\overline b\,\overline u)}\big)\Big],\notag\\
 p^2\mathcal B_\eta&=\mathfrak{R}\Big[\mathcal B^{(\overline bb)}+\tfrac12\big(\mathcal B^{(\overline ub)}+\mathcal B^{(\overline bu)}\big)\Big],&
 \mathcal B_{\Sigma^b}&=-\tfrac12\mathfrak{R}\Big[\mathcal B^{(\overline b\,\overline b)}+\tfrac12\big(\mathcal B^{(\overline u\,\overline b)}+\mathcal B^{(\overline b\,\overline u)}\big)\Big].
 \label{eq:mhd-fd-onshell}
\end{align}
With $\overline{\bm z}^\pm=\tfrac12(\overline{\bm u}\pm\overline{\bm b})$, $p^2(\mathcal B_\nu+\mathcal B_\eta)$ is twice the real part of the bubble diagonal in $\bm z^+$, and $p^2(\mathcal B_\nu-\mathcal B_\eta)$ is the part of the off-diagonal components that is symmetric under the interchange $\bm z^+\leftrightarrow\bm z^-$. The imaginary parts are odd in $\bm p\cdot\bm b$. Those of the mixed response blocks renormalize the Alfv\'en frequency. As for $\theta=0$ in \eqref{eq:mhd-rcv-theta}, the form factor follows the induction block, here averaged over the two polarizations,
\begin{align}
 (\bm p\cdot\bm b)\,\mathcal B_\ell=-\frac12\sum_{\iota\in\{n,c\}}\mathfrak{I} \left[\mathcal B^{(\overline bu),\iota}\right],
 \label{eq:mhd-fd-ell-projection}
\end{align}
which for $\bm b\to0$ and field-independent symbols is the flow of $\ell_{S,k}$ in \eqref{eq:mhd-rcv-projections}. As in Section~\ref{sec:running-cubic-vertices}, Galilean invariance makes $\mathcal B_\ell$ vanish at $\bm p=0$, so that \eqref{eq:mhd-fd-flow-ell} preserves $\ell_k(0,\bm b)=1$. The remaining imaginary parts belong to the difference between the Lorentz and the induction entry, to the mixed noise and to the frequency dependence, none of which the ansatz resolves.

With $\hat{\bm b}=\bm b/(\nu_*k)$, $\hat\Xi_{lm}=\Xi_{lm}/(\nu_*k)^2$, and the polarization kernels and $\mathcal B_X$ made dimensionless with $\nu_*$ and $D_*$ as in the leading order, the flow at fixed $\hat{\bm p}$ and $\hat{\bm b}$ is
\begin{align}
 \partial_s\hat{\bm X}_k=w_X\,\hat{\bm X}_k+\hat p\,\partial_{\hat p}\hat{\bm X}_k-(\eta_\nu-1)\,\hat{\bm b}\cdot\partial_{\hat{\bm b}}\hat{\bm X}_k
 +\hat{\mathcal B}_X-\hat\Xi_{lm}\,\frac{\partial^2\hat{\bm X}_k}{\partial\hat b_l\,\partial\hat b_m},
 \label{eq:mhd-fd-flow-dimensionless}
\end{align}
with $w_\nu=w_\eta=\eta_\nu$ and $w_{\Sigma^u}=w_{\Sigma^b}=3$, since $\partial_s\ln(\nu_*k)=1-\eta_\nu$. The form factor is dimensionless, $\hat\ell_k(\hat{\bm p},\hat{\bm b})=\ell_k(\bm p,\bm b)$. With $\hat\omega_A=\omega_A/(\nu_*k^2)=(\hat{\bm p}\cdot\hat{\bm b})\,\hat\ell_k$, its flow \eqref{eq:mhd-fd-flow-ell} becomes
\begin{align}
 \partial_s\hat\ell_k=\hat p\,\partial_{\hat p}\hat\ell_k-(\eta_\nu-1)\,\hat{\bm b}\cdot\partial_{\hat{\bm b}}\hat\ell_k
 +\hat{\mathcal B}_\ell-\frac{\hat\Xi_{lm}}{\hat{\bm p}\cdot\hat{\bm b}}\,\frac{\partial^2\hat\omega_A}{\partial\hat b_l\,\partial\hat b_m}.
 \label{eq:mhd-fd-flow-ell-dimensionless}
\end{align}
Here $\hat{\mathcal B}_\ell$ is $\mathcal B_\ell$ as a function of $\hat{\bm p}$ and $\hat{\bm b}$. The form factor starts from $\hat\ell_\Lambda=1$.


At $\alpha=1$ the flow approaches a fixed point (Appendix~\ref{Appendix_numerics}) with $|\eta_\nu-4/3|<10^{-6}$, $\hat g_*=130.97$, against $96.2$ in the leading order and $65.9$ with the running vertices of Section~\ref{sec:running-cubic-vertices}, and $\hat\Xi(0)=1.498$. At $\bm b=0$ the form factor falls from $\hat\ell_k=1$ at $\hat p=0$ to $0.49$ at $\hat p\approx250$ and stays between $0.49$ and $0.51$ up to $\hat p\approx10^6$, close to the front at $p\approx\Lambda$, in contrast to the decay $\hat\ell_*\propto\hat p^{-1/3}$ of Section~\ref{sec:running-cubic-vertices}. At strong field it depends mainly on the direction of $\hat{\bm b}$. Along $\hat{\bm p}$ it returns to one, while across $\hat{\bm p}$ it decreases further, to $0.32$ at the largest resolved field $|\hat{\bm b}|=128$, where it still falls by $0.009$ per unit of $s$. Figures~\ref{fig:mhd-fd-energy-spectra} and~\ref{fig:mhd-fd-spectral-slopes} show the spectra \eqref{eq:mhd-normalized-energy-densities} at $\bm b=0$ and their local slopes at $s=-15$. For $16\le\hat p\le2048$ the total spectrum follows $\widehat E_{u+b}\propto\hat p^{-5/3+\delta}$ with $\delta=0.126$, neither following Kolmogorov nor Iroshnikov-Kraichnan scaling.
The local exponent is stationary in $s$ but not constant in $\hat p$. It decreases slowly, from $\delta=0.132$ at $\hat p=16$ to $0.119$ at $\hat p=2048$. With the form factor held at its bare value, $\ell_k=1$, the flow gives $\delta=0.125$ with a variation of $\pm0.0015$ over the same range. Like the exponent $-5/3$ of the closures without field dependence, the exponent $-5/3+\delta$ is thus the same, within this variation, whether the magnetic vertices run or stay bare.
The kinetic and magnetic spectra approach equipartition, $E_u/E_b=0.83$ at $\hat p=16$ and $0.98$ at $\hat p=2048$, with $E_b-E_u\propto\hat p^{-1.96}$, against $p\,E_{u+b}^2\propto\hat p^{-2.08}$ in the relation $E_b-E_u\propto p\,E_{u+b}^2$ of \cite{MuellerGrappin2005}. The magnetic excess thus decays with $\hat p$ and does not level off as in Section~\ref{sec:running-cubic-vertices}.

%
\begin{figure}[htbp]
 \centering
 \begin{minipage}[t]{0.49\linewidth}
  \vspace{0pt}
  \centering
  \input{figures/field-dependent-running-ell-20261220/energy-spectra.tikz}
  \caption{Normalized kinetic, magnetic, and total energy spectra at $\bm b=0$ from the mean-field-resolving closure with the running form factor at $s=-15$. In the inertial range $\widehat E_{u+b}\propto\hat p^{-5/3+\delta}$ with $\delta=0.126$ (Figure~\ref{fig:mhd-fd-spectral-slopes}).}
  \label{fig:mhd-fd-energy-spectra}
 \end{minipage}\hfill
 \begin{minipage}[t]{0.49\linewidth}
  \vspace{0pt}
  \centering
  \input{figures/field-dependent-running-ell-20261220/spectral-slopes.tikz}
  \caption{Local slopes of the spectra of Figure~\ref{fig:mhd-fd-energy-spectra}. The inset shows the ultraviolet range. The horizontal guides mark $-5/3$, $-3/2$, and $-5/3+\delta$ with $\delta=0.126$ from the mean slope of the total spectrum over $16\le\hat p\le2048$.}
  \label{fig:mhd-fd-spectral-slopes}
 \end{minipage}
\end{figure}

The exponent follows from \eqref{eq:mhd-fd-flow-dimensionless} at $\bm b=0$, where the polarizations coincide, the drift term vanishes and $\hat\Xi_{lm}=\hat\Xi(0)\,\delta_{lm}$. With $\beta_X=\hat{\mathcal B}_X/\hat X_k$ and $\xi_X=\hat\Xi(0)\operatorname{tr}\Delta_{\hat{\bm b}}\hat{\bm X}_k/\operatorname{tr}\hat{\bm X}_k$ at $\bm b=0$, a stationary solution and \eqref{eq:mhd-energy-densities} give
\begin{align}
 \frac{\partial\ln E_u}{\partial\ln p}=\eta_\nu-3+\big(\xi_{\Sigma^u}-\xi_\nu\big)-\big(\beta_{\Sigma^u}-\beta_\nu\big),
 \label{eq:mhd-fd-exponent}
\end{align}
and the same for $E_b$ with $\Sigma^b$ and $\eta$. In the leading order $\xi_X=0$ and $\beta_{\Sigma^u}-\beta_\nu\to0$ for $\hat p\gg1$, so that the exponent is $\eta_\nu-3=-5/3$. Here $\eta_\nu=4/3$, and with $E_{u+b}=E_u+E_b$ the total spectrum has the local exponent $-5/3+\delta$ with
\begin{align}
 \delta=\sum_{a}\frac{E_a}{E_{u+b}}\left(\big(\xi_{\Sigma^a}-\xi_{X_a}\big)-\big(\beta_{\Sigma^a}-\beta_{X_a}\big)\right),\qquad X_u=\nu,\quad X_b=\eta.
 \label{eq:mhd-fd-delta}
\end{align}
On the plateau the bubble terms of $u$ and $b$ cancel in the weighted sum to within $4\times10^{-4}$, so that
\begin{align}
 \delta\approx\sum_a\frac{E_a}{E_{u+b}}\big(\xi_{\Sigma^a}-\xi_{X_a}\big).
 \label{eq:mhd-fd-delta-curvature}
\end{align}
The slow decrease of the local exponent is that of this sum, from $0.131$ at $\hat p=16$ to $0.120$ at $\hat p\approx2000$. The running form factor raises all four curvatures $\xi_X$, by $0.07$ to $0.09$ at $\hat p\approx250$, where $\xi_\nu=0.155$ against $0.084$ for $\ell_k=1$, but the sum \eqref{eq:mhd-fd-delta-curvature} changes by less than $0.007$.
By \eqref{eq:mhd-fd-flow-dimensionless}, $\partial_s\ln\hat X_k$ contains $-\xi_X$. A positive $\delta$ thus means that, towards the infrared, the tadpole raises the random forcing $\Sigma^a$ relative to the damping $X_a$ at the constant rate $\delta$ per unit $s$. Hence $E_{u+b}(p)\propto\varepsilon_{\mathcal E}^{2/3}k^{-\delta}p^{-5/3+\delta}$, and the inertial range does not decouple from the scale $k$ of the energy-containing range.

The scale $k$ can be traded for the root-mean-square magnetic field $b_{\mathrm{rms}}$, with $b_{\mathrm{rms}}^2=2\int_0^\infty dp\,E_b(p)$ and $E_b$ of \eqref{eq:mhd-energy-densities} at $\bm b=0$. At the fixed point $b_{\mathrm{rms}}=\hat b_{\mathrm{rms}}\,(\varepsilon_{\mathcal E}/k)^{1/3}$ with $\hat b_{\mathrm{rms}}=1.60$, and the plateau of the total spectrum reads
\begin{align}
 E_{u+b}(p)=C_\delta\,\varepsilon_{\mathcal E}^{2/3-\delta}\,b_{\mathrm{rms}}^{3\delta}\,p^{-5/3+\delta},\qquad
 C_\delta=\hat p^{\,5/3-\delta}\,\widehat E_{u+b}(\hat p)\,\hat b_{\mathrm{rms}}^{-3\delta}.
 \label{eq:mhd-fd-amplitude}
\end{align}
For $\delta=0$ this is the Kolmogorov form, and for $\delta=1/6$ the Iroshnikov-Kraichnan form $(\varepsilon_{\mathcal E}b_{<})^{1/2}p^{-3/2}$ of the introduction with $b_<=b_{\mathrm{rms}}$. The median over $16\le\hat p\le2048$ is $C_\delta=1.18$, and $C_{\delta,\Pi}=(\varepsilon_{\mathcal E}/\Pi_{\mathcal E})^{2/3-\delta}C_\delta=1.41$ per flux, with $\Pi_{\mathcal E}=0.715\,\varepsilon_{\mathcal E}$ from \eqref{eq:mhd-friction-loss}. For $\ell_k=1$ both are lower by $2\%$. Both $\delta$ and these amplitudes refer to $\alpha=1$. Their dependence on the regulator has not been determined.

%% file: chapters/Conclusion.tex
\section{Conclusion}
The present work classifies the extended symmetries of the forced magnetohydrodynamic Martin-Siggia-Rose-Janssen-de~Dominicis action within the class of point transformations whose characteristics are affine in the fields, see Appendix~\ref{Appendix_Symmetries} for definitions. In this class, all transformations leaving the action invariant modulo a divergence and a term linear in the fields are either generated by the corresponding Navier-Stokes generators \cite{Canet2015} or are exact symmetries \cite{Cheviakov2014}.
With those transformations established, we proposed a minimal extension of the leading-order closure of \cite{Canet2016} to magnetohydrodynamics. Forcing only the parity-invariant sector, the flow reaches a fixed point at which the total energy spectrum follows the Kolmogorov $-5/3$ law with a constant amplitude in all resolved momentum bands. 
Unlike the exponent, the amplitude depends on the regulator. The regulators remove part of the injected energy at large scales, so that less of it passes through the inertial range. Normalized by this flux, the amplitude rises from $1.03$ without friction to a stationary value as the regulator amplitude grows. By the principle of minimal sensitivity, we estimate $C^{u+b}_{K,\Pi}\approx1.41$, or $C^{u+b}_{2,\Pi}\approx1.85$ for the second-order structure function. Magnetic cubic vertices that run with a common form factor, whose two projections are the couplings of Alfv\'en waves, raise these estimates to $1.43$--$1.44$ and $1.88$--$1.89$. The range reflects the projection of the vertex flow. Unlike the fixed vertex, the running vertices reach no fixed point by $s=-30$ for weak regulators. The kinetic and magnetic spectra alone are not pure power laws, due to the exchange of energy. With running vertices, both follow the $-5/3$ law with a magnetic excess, $C^u_K/C^b_K\approx0.62$--$0.70$. Direct numerical simulations of isotropic, nonhelical magnetohydrodynamic turbulence without mean field find $C_K=1.8$ for balanced Elsasser fields \cite{Verma2025}, $C_K=2.0$ at higher resolution \cite{Verma2026}, and $C_K\geq3.5$ \cite{Beresnyak2011}, where $C_K=4.2\pm0.2$ is inferred from simulations with a strong mean field, with differing definitions of spectra and fluxes.

In these two closures the large-scale magnetic field acts on the inertial range only through the cubic vertices, and both yield the Kolmogorov exponent. The mean-field-resolving closure of Section~\ref{sec:field-dependent-closure} contains them as its field-independent limits. It lets the four kernels and the form factor of the magnetic vertices depend on a uniform magnetic field and thereby resums the couplings of all orders in the large-scale field. At vanishing field, where the spectra are read off, this adds a single term to the flow of the preceding closures, the tadpole of the large-scale magnetic fluctuations, which acts as a diffusion of the kernels in field space. Towards the infrared it raises the random forcing relative to the damping at a constant rate $\delta$ per unit of $s$, and the fixed point changes. The total energy spectrum follows
\begin{align}
 E_{u+b}(p)\propto\varepsilon_{\mathcal E}^{2/3-\delta}\,b_{\mathrm{rms}}^{3\delta}\,p^{-5/3+\delta},\qquad\delta\approx0.126,
 \label{eq:mhd-conclusion-scaling}
\end{align}
an exponent of $-1.54$ between the Kolmogorov and the Iroshnikov-Kraichnan value. The inertial range no longer decouples from the energy-containing range, whose root-mean-square magnetic field $b_{\mathrm{rms}}$ enters as in the phenomenology of Iroshnikov and Kraichnan, but with the power $3\delta\approx0.38$ instead of $1/2$. The exponent is the same whether the magnetic vertices run or stay bare, $\delta=0.126$ against $0.125$, within the variation of $\pm0.007$ of the local exponent over the inertial range. It thus originates from the field dependence of the kernels and not from the renormalization of the vertices. The persistent magnetic excess of the running vertices does not survive the field dependence. The kinetic and magnetic spectra approach equipartition, with an excess that decays close to the relation $E_b-E_u\propto p\,E_{u+b}^2$ of \cite{MuellerGrappin2005}.

\begin{table}[!b]
 \centering
 \caption{Exponent of the total energy spectrum in phenomenologies, direct numerical simulations, solar-wind observations at $1\,\mathrm{AU}$ and in the closures of the present work. Where the turbulence is anisotropic, the exponent refers to the spectrum across the mean or local magnetic field. For Section~\ref{sec:field-dependent-closure} the mean of the local exponent over the inertial range and its variation are given.}
 \label{tab:mhd-exponents}
 \begin{tabular}{lll}
  \hline
  Source & Setting & Exponent\\
  \hline
  \cite{Kolmogorov1941} & strong cascade, isotropic & $-5/3$\\
  \cite{GoldreichSridhar1995} & strong cascade, critically balanced & $-5/3$\\
  \cite{Iroshnikov1964}, \cite{Kraichnan1965} & cascade limited by Alfv\'en waves & $-3/2$\\
  \cite{Boldyrev2006} & scale-dependent alignment & $-3/2$\\
  \cite{Galtier2000} & weak turbulence & $-2$\\
  \cite{Grauer1994} & Iroshnikov-Kraichnan with intermittency & $-1-\zeta_2=-1.543$\\
  \cite{Chandran2015} & alignment and intermittency & $-1.52$\\
  \hline
  \cite{MuellerGrappin2005} & simulation, no mean field, decaying & $-5/3$\\
  \cite{Lee2010} & simulation, no mean field, decaying & $-2$, $-5/3$, $-3/2$\\
  \cite{Perez2012} & simulation, strong mean field & $-3/2$\\
  \cite{Beresnyak2011} & simulation, strong mean field & $-5/3$\\
  \hline
  \cite{Podesta2010} & solar wind, highly Alfv\'enic & $-1.540\pm0.033$\\
  \cite{Borovsky2012} & solar wind, all types of wind & $-1.52$\\
  \cite{Chen2013} & solar wind, all intervals & $-1.62$\\
  \hline
  Sections~\ref{sec:leading-order-closure} and~\ref{sec:running-cubic-vertices} & field-independent kernels & $-5/3$\\
  Section~\ref{sec:field-dependent-closure} & field-dependent kernels and form factor & $-1.541\pm0.007$\\
  \hline
 \end{tabular}
\end{table}

Table~\ref{tab:mhd-exponents} places this exponent among phenomenologies, simulations and observations. The phenomenologies of strong turbulence give $-5/3$ or $-3/2$, and weak turbulence gives $-2$. Exponents between $-5/3$ and $-3/2$ arise from intermittency. The Iroshnikov-Kraichnan scaling with log-Poisson statistics of \cite{Grauer1994} and \cite{Politano1995} gives the exponent $\zeta_2=5/4-2^{-1/2}$ of the second-order structure function of the Elsasser fields, which corresponds to the spectrum $p^{-1-\zeta_2}=p^{-1.543}$, and the model of \cite{Chandran2015} gives $-1.52$ across a strong mean field. The exponent of \eqref{eq:mhd-conclusion-scaling} matches the first of these values closely. In the form $p^{-5/3+\delta}$ that model has $\delta=2^{-1/2}-7/12\approx0.124$, against $\delta\approx0.126$ found here, and the difference is smaller than the variation of the local exponent over the inertial range. The agreement concerns the second-order exponent alone. That model is defined by the structure functions of all orders, on which the present closure of the two-point functions makes no statement, and in \eqref{eq:mhd-conclusion-scaling} the deviation from $-5/3$ has a different origin, the coupling of the inertial range to the large-scale magnetic field instead of intermittency. Whether the two are related is an open question. For the setting closest to ours, isotropic and nonhelical without mean field, the decaying simulation of \cite{MuellerGrappin2005} shows $-5/3$, and the compensated spectra of the forced simulations of \cite{Verma2025,Verma2026} agree better with $-5/3$ than with $-3/2$, without a sharp contrast between the two, while the decaying flows of \cite{Lee2010} show $-2$, $-5/3$ or $-3/2$ depending on the initial field. With a strong mean field, \cite{Perez2012} find $-3/2$ and \cite{Beresnyak2011} $-5/3$. In the solar wind at $1\,\mathrm{AU}$, \cite{Podesta2010} find the average exponent $-1.540\pm0.033$ of the total energy spectrum in highly Alfv\'enic wind, and \cite{Borovsky2012} and \cite{Chen2013} find mean values of $-1.52$ and $-1.62$ in larger ensembles. The agreement of the first value with \eqref{eq:mhd-conclusion-scaling} should not be overrated. According to \cite{Podesta2010} the measured exponent varies from about $-5/3$ at vanishing to about $-3/2$ at large normalized cross helicity, whereas the ensemble considered here is isotropic, incompressible and, by the magnetic reversal symmetry, free of cross helicity.

These results are limited by the leading-order truncation. It keeps the cubic vertices bare, or dresses the magnetic ones with a single form factor, and retains only the explicit scale dependence of regulator and forcing. Vertices of higher order enter only with magnetic legs at zero momentum and frequency, through the field dependence of the kernels and of the form factor. The kernels do not depend on frequency, and of the imaginary parts of the bubble on the Alfv\'en shell only that of the induction block is accounted for, through the form factor.

The exponent \eqref{eq:mhd-conclusion-scaling} is the result of one truncation, evaluated for one regulator and at one numerical resolution.
The variation of its local value over the inertial range is about five times smaller in the flow with bare vertices, and whether it originates from the closure or from the resolution and the cutoff of the field variable is not determined. Fortifying the exponent therefore requires extended truncations, which lift the restrictions named above, and numerical runs at higher resolution, in particular in the field variable. The amplitude $C_\delta$ of \eqref{eq:mhd-fd-amplitude} takes the place of the Kolmogorov constant. Like $C^{u+b}_K$ it depends on the regulator, and the value given in Section~\ref{sec:field-dependent-closure} refers to $\alpha=1$ only. It must be determined by the principle of minimal sensitivity from a sweep over the regulator amplitude, as in Table~\ref{tab:mhd-regulator}. Since one evaluation of the field-resolved flow takes about a thousand times as many evaluations of the integrand as in the leading order, this study is computationally heavy. It has not been undertaken yet and will be reported separately.
\FloatBarrier

%% file: chapters/Appendix_Symmetries.tex
\section{Lie Group Methods for Extended Symmetries} \label{Appendix_Symmetries}
The following discussion of extended symmetries and notation follows \cite{Olver1986}.
Recall Noether's theorem that every variational symmetry of a Lagrangian $\mathcal{L}(\bm{\phi},..,\partial^n \bm{\phi})$, that is, every Lie group whose generator leaves $\mathcal{L}$ invariant modulo a divergence, yields a conservation law of the Euler-Lagrange equations $\EL(\mathcal{L})=0$. A Lie symmetry of $\EL(\mathcal{L})=0$ need not be variational. We consider an infinitesimal variational symmetry in evolutionary form
\begin{align}
	\pr \bm{v}_Q(\mathcal{L}) = \Fd{\mathcal{L}}(Q) =\mathsf{Div}(\bm{B}),
\end{align}
where $\Fd{\mathcal{L}}$ denotes the Fr\'echet derivative of $\mathcal{L}$. Integration by parts gives $\pr \bm{v}_Q(\mathcal{L})=Q\cdot\EL(\mathcal{L})+\mathsf{Div}(\bm{\theta}_Q)$, hence $\mathsf{Div}(\bm{B}-\bm{\theta}_Q)=Q\cdot\EL(\mathcal{L})$, and $\bm{B}-\bm{\theta}_Q$ is the Noether current, conserved on solutions. Note also that the Fr\'echet derivative of the Euler-Lagrange expressions is self-adjoint, $\Fd{\EL(\mathcal{L})}=\Fd{\EL(\mathcal{L})}^\ast$.
As a generalization of a true symmetry, let us define as a linear-contact Ward identity the action of a Lie group that acts on the Lagrangian as follows
\begin{align}
	\pr \bm{v}_Q(\mathcal{L}) = \mathsf{Div}(\bm{B}) + \gamma(x)\cdot \bm{\phi},
\end{align}
that is leaving the action invariant modulo a linear contact term. Again $\bm{v}_Q$ is the generator of the group action in evolutionary form. Furthermore, the variation  $\pr \bm{v}_Q(\bm{J}\bm{\phi})$ shall be linear in the dependent variables, modulo a divergence. The variation of the generating functional then reads 
\begin{align}
	\delta_{\bm{v}_Q}(\mathcal{Z})=0 = \int_x \left(\bm{J}\cdot\langle Q \rangle-\gamma\cdot\langle \bm{\phi} \rangle\right).
\end{align}
We now focus on how to find such identities. Applying the Euler operator to the invariance condition for the Lagrangian yields
\begin{align}
	\EL (\pr \bm{v}_Q(\mathcal{L})) &= \EL (Q \cdot \EL \left(\mathcal{L}\right)) =\pr \bm{v}_Q(\EL(\mathcal{L})) + \Fd{Q}^\ast (\EL(\mathcal{L})) =\gamma(x) 
\end{align}
where $\Fd{Q}^\ast$ is the adjoint of the Fr\'echet derivative. The previous result follows immediately from 
\begin{align}
	\EL (\bm{A}\cdot\bm{B}) &= \Fd{A}^\ast (\bm{B}) + \Fd{B}^\ast (\bm{A})
\end{align}
and the fact that the Euler-Lagrange equations are self-adjoint. 
As a necessary condition for the existence of such a group action, we may restrict ourselves to the subset $\EL(\mathcal{L})=0$, such that we obtain
\begin{align} \label{EL82}
	\pr \bm{v}_Q(\EL(\mathcal{L})) =\gamma 
\end{align} 
which, for point transformations, is solved by the standard Lie algorithm. It is a necessary condition only and yields candidate generators. We additionally restrict ourselves to characteristics $Q$, which are at most linear in the dependent variables, as discussed in Section~\ref{Symmetries}. Applying the Euler operator to the source term of the generating functional yields
\begin{align}
	\EL (\bm{J}\cdot \bm{Q}) &= \Fd{Q}^\ast (\bm{J})
\end{align}
which must be a function solely of $x$ and $\bm{J}(x)$, if we wish the total variation of $\mathcal{Z}$ to only involve the average fields and no higher-order correlation functions. Assuming a point-transformation $Q^i=(\eta^i(x,\phi)-\xi^j(x,\phi) \phi_j^i)$ yields
\begin{align}
	\Fd{Q}^\ast(\bm{J})^i = (-\mathsf{D})_I \left(\frac{\partial Q^k}{\partial \phi^i_I} J^k\right) =\left(\frac{\partial \eta^k}{\partial \phi^i} - \frac{\partial \xi^l}{\partial \phi^i} \phi_l^k \right)J^k+ \mathsf{D}_j (\xi^j J^i)
\end{align}
where capital letters denote multi-indices and $\phi^i_J = D_J \phi^i$. The previous result can be split at the $\phi^{(1)}$-jet to yield
\begin{align} \label{59}
	\propto \bm{\phi}^{(1)}: \; 0 = J^k \frac{\partial \xi^j}{ \partial \phi^i}-  J^i \frac{\partial \xi^j}{ \partial \phi^k}
\end{align}
which must hold for all $J(x)$ and thus $\xi=\xi(x)$.
The terms dependent on $\phi$ then read
\begin{align}
	\bm{\phi}: \; f(x,\bm{J}^{(1)}) = \left( \frac{\partial \eta^k}{\partial \phi^i} +\frac{\partial \xi^j}{\partial x^j} \delta^i_k \right)J^k + \xi^j \frac{\partial J^i}{\partial x^j}
\end{align}
from which it follows that $\eta$ can be at most linear in the dependent variables $\phi$.
Instead of evaluating at $\EL(\mathcal{L})=0$ let us explicitly keep an arbitrary source-term and evaluate at $\EL(\mathcal{L})-\bm{J}=0$, resulting in 
\begin{align}
	\pr \bm{v}_Q(\EL(\mathcal{L})) \rvert_{\EL(\mathcal{L})-\bm{J}=0} =\gamma-\Fd{Q}^\ast(\bm{J}) 
\end{align} 
We now introduce an extended generator, treating $\bm{J}$ as a dependent variable
\begin{align}
	\bm{v}_{\tilde{Q}} = Q^i \frac{\partial}{\partial \phi^i} + (\zeta^i- \xi^j J_j^i) \frac{\partial}{\partial J^i} 
\end{align}
or equivalently
\begin{align}
    \tilde{\bm{v}}= \bm{v}+ \zeta^i  \frac{\partial}{\partial J^i}
\end{align}
We then find the variation of the Euler-Lagrange expressions with source
	\begin{align}
		\pr \bm{v}_{\tilde{Q}}(\EL(\mathcal{L}) -\bm{J})^i\rvert_{\EL(\mathcal{L})-\bm{J}=0}
        &= \gamma^i - J^k \left( \frac{\partial \eta^k}{\partial \phi^i} +\xi^j_j \delta^i_k \right) - \xi^j J^i_j- \left(\zeta^i- \xi^j J_j^i\right).
	\end{align}
The monomials involving derivatives of the dependent variables vanish as before, and if we let
\begin{align}
	\zeta^i(x,\bm{J}) = \gamma^i - J^k\left(\frac{\partial \eta^k}{\partial \phi^i}  + \xi^j_j \delta^i_k \right)
\end{align}
the right-hand side vanishes. Hence the invariance condition reads
\begin{align}
	&\pr \bm{v}_{\tilde{Q}}(\EL(\mathcal{L}) -\bm{J})\rvert_{\EL(\mathcal{L})=\bm{J}} =0 \\
	& \tilde{\bm{v}} = \xi^i \frac{\partial}{\partial x^i} + \eta^i \frac{\partial}{\partial \phi^i} +  \left(\gamma^i - J^k\left(\frac{\partial \eta^k}{\partial \phi^i}  + \xi^j_j \delta^i_k \right)\right) \frac{\partial}{\partial J^i}
\end{align}
and we may find Ward identities through a Lie-group analysis of a modified set of Euler-Lagrange equations with an explicit source term and the generator as above. The construction above is necessary, yet not sufficient. Checking invariance a posteriori remains a necessary step. The forcing term of \eqref{MSRJD_MHD} is spatially nonlocal and not part of the local Lagrangian treated here. However, the method readily generalizes to incorporate arbitrary bi-local terms. 
The variation of the forcing term vanishes for the gradient shift, since $\nabla\lambda\in\ker(\mathcal{N}_b)$, and gives the term linear in $\overline{\bm{u}}$ of the response-field shift. Within point transformations, whose characteristics are then affine in the fields, this procedure yields the generators of Section~\ref{Symmetries}. Generalized symmetries, with characteristics depending on derivatives of the fields, are not classified here.

%% file: chapters/Appendix_Numerics.tex
\section{Numerical Implementation of the Flow Equations} \label{Appendix_numerics}
The dimensionless, momentum-dependent couplings are represented by Chebyshev
interpolants on a compactified momentum domain. Chebyshev-Gauss-Lobatto
points on $x\in[-1,1]$ are mapped to the physical half-line by
\begin{equation}
 \hat p=L\left(\frac{1+x}{1-x}\right)^{\gamma/2},
 \qquad L>0,\quad \gamma>0.
\end{equation}
Here $L$ sets the momentum scale of the mapping and $\gamma$ controls its
stretching. The numerical calculations were performed with $L=4$ and $\gamma=3$. The endpoints represent zero and infinite momentum. The latter
incorporates the prescribed ultraviolet limits, so no extrapolation beyond
the collocation domain is required.
A comparison of compactification with power-law extrapolations shows agreement of both methods.
Momentum derivatives are evaluated using
the Chebyshev differentiation matrix and the appropriate mapping Jacobian.
All evolved profiles are evaluated at intermediate momenta by barycentric
interpolation, while known momentum envelopes and the prescribed forcing are
evaluated analytically.

The viscosity profile is normalized at $\hat p=1$. Its normalization condition
determines the viscosity anomalous dimension algebraically at each flow
evaluation. The viscosity amplitude is evolved through its logarithm, while
the dependent profile value and ultraviolet endpoint values are eliminated
from the independent unknowns.

Within the present frequency-independent closure, the internal frequency
integrals are evaluated analytically. After reduction of the rotational
tensor contractions, the remaining radial momentum and polar-angle
integrations use tensor-product Gauss-Legendre quadrature. The radial
integral is truncated at $\hat q=8$, distinct from the
semi-infinite domain of the evolved profiles. The regulator insertion is
routed onto the radial integration line, where it localizes the integral.

The flow starts at $s=0$, where $k=\Lambda$, from the bare action with its one-loop correction, $\Gamma_\Lambda=S+\frac12\mathsf{Tr}\ln(S^{(2)}+R_\Lambda)$. We set $\nu=\eta=1$ and $\varepsilon_u=\varepsilon_b=1$, so that $\chi_k=1$, and $\Lambda=4$, so that the initial coupling $\hat g_\Lambda=8\pi^{3/2}/(3\Lambda^4)\approx0.058$ is weak.

Evolution in RG time uses an implicit, variable-step BDF2 method. Startup
uses backward Euler, with one full step and two half steps providing an
error estimate. Subsequently, an
embedded backward-Euler solution is compared with the BDF2 solution to obtain an error estimate and adaptive time-step size. 

Each implicit step is solved by damped, inexact Newton iterations with
restarted GMRES. Jacobian-vector products use forward finite differences
of the trace, with the explicit transport, scaling and normalization
derivatives treated analytically.

The form factor $\hat\ell_k$ of Section~\ref{sec:running-cubic-vertices} has no prescribed ultraviolet value. At fixed $\hat p$, the transport term $\hat p\,\partial_{\hat p}\hat\ell_k$ of its flow carries $\hat\ell_k$ along lines of fixed physical momentum $p=k\hat p$, toward larger $\hat p$ as $k$ decreases. Infinite momentum is therefore an outflow boundary, where no condition may be imposed. With $\hat\ell_k(\infty)=1$ imposed on the grid above, $\hat\ell_k$ turns negative and oscillates on the grid scale from $s\approx-12$. For the running vertices we therefore use the Chebyshev-Gauss-Radau nodes $x_j=-\cos\left(2\pi j/(2N+1)\right)$, $j=0,\dots,N$, which omit $x=1$, and the map
\begin{equation}
 \hat p=L\,\frac{\sqrt t}{(1-t)^{\gamma/2}},\qquad t=\frac{1+x}{2},
 \label{eq:mhd-rcv-radau-map}
\end{equation}
with $N=128$, $L=4$ and $\gamma=3$. A profile that is analytic in $\hat p^2$ is analytic in $x$ at the origin. The ultraviolet tail $\hat\ell_*\propto\hat p^{-1/3}$ is a branch point $(1-x)^{\gamma/6}$ at the outflow end, so the Chebyshev coefficients of $\hat\ell_*$ decay only algebraically, asymptotically as $n^{-1-\gamma/3}$. During the flow, the profiles change behind a front at $p\approx\Lambda$, that is at $\hat p\approx \exp(-s)$, which leaves the domain through the outflow end. 
For weak stretching, $\gamma=1$, the outer nodes are too coarse for the front, and $\hat\ell_k$ oscillates while the front crosses them.
Stronger stretching, $\gamma=3$, extends the grid much farther into the ultraviolet and removes these oscillations. While the front passes the coarsest nodes, the inertial range shows a small transient deviation, which relaxes before the fixed point is reached.
As a check, the flow is also integrated on $\hat p\le\hat p_{\max}=64$, with every profile continued beyond $\hat p_{\max}$ by a power law with fitted exponent. Since the radial loop integral is truncated at $\hat q=8$, the loops at $\hat p<\hat p_{\max}-8$ do not sample the continuation. For $\hat p\le30$, the fixed points of both discretizations agree to $10^{-5}$ in all profiles, and to $10^{-4}$ in $\hat g_*$ and all Kolmogorov constants for $0\le\theta\le1$.

The mean-field-resolving closure of Section~\ref{sec:field-dependent-closure} keeps the first momentum grid above, with $N=224$ nodes, and its initial state. The endpoint of infinite momentum remains an outflow boundary for $\hat\ell_k$, whose value there is that of the interpolant through the finite nodes. The field dependence adds two variables, the field strength $|\hat{\bm b}|$ and an angle between $\hat{\bm b}$ and $\hat{\bm p}$, both discretized spectrally. The field strength uses an even Chebyshev series in $\operatorname{arsinh}|\hat{\bm b}|$ on $17$ Chebyshev-Gauss-Lobatto nodes from $\hat{\bm b}=0$ to the cutoff $\hat b_{\max}=128$, beyond which the kernels are taken as constant. The angle uses a Chebyshev series in $2y^2-1$ on $20$ Chebyshev-Gauss nodes, with $y=\operatorname{arsinh}(\hat b_\parallel/\beta)/\operatorname{arsinh}(|\hat{\bm b}|/\beta)$ and a scale $\beta$ of order one, so that $\hat b_\parallel=O(1)$ is resolved at strong field. For each kernel we evolve $\tfrac12(\hat X^n_k+\hat X^c_k)$ and the bounded combination $(1+|\hat{\bm b}|^2)\hat X^{cn}_k$, and in addition $\hat\ell_k$. Its value at $\hat{\bm b}=0$ is the mean of its limits along the $20$ rays of the field grid, which differ by up to $0.012$ at $s=-15$.

On a field the loop integrand has thin resonance layers, where the Alfv\'en frequencies of the two lines add up to the external frequency. We integrate in cylindrical coordinates about $\hat{\bm b}$ over $|\hat{\bm q}|\le6$, locate the layers on every line parallel to $\hat{\bm b}$ by root finding and place Gauss-Legendre nodes on both sides of each layer. One evaluation of the bubble on all nodes then takes $6.5\times10^{8}$ evaluations of the integrand, about a thousand times as many as in the leading order, and about $100$ seconds on $188$ cores. The Newton-Krylov iteration of the adaptive scheme above needs many such evaluations per step and is out of reach. We therefore use a linearly implicit BDF2 method with the constant step $\Delta s=-0.02$, which has no embedded error estimate. The bubble and $\hat\Xi$ are evaluated once per step, at the state extrapolated from the two previous steps, while transport, scaling, drift and field-space diffusion are treated implicitly, which for each kernel reduces to one Sylvester equation. Between $s=-14$ and $s=-15$, $\eta_\nu$, $\hat g_k$ and $\hat\Xi(0)$ change by less than $4\times10^{-6}$ in relative terms. A restart over $0.2$ units of $s$ with $16$ instead of $20$ angular nodes changes the kernels by less than one per cent. The dependence of the fixed point on $\hat b_{\max}$, on the number of field nodes, on the loop rule and on the step has not been examined.

%% file: chapters/Appendix_FluxNormalization.tex
\section{Energy Flux and Normalization} \label{Appendix_flux}
The regulator term of the velocity pair contains $\overline{\bm u}R^u_k\bm u$ as well as the forcing $-\overline{\bm u}\mathcal N^u_k\overline{\bm u}$, and likewise for the magnetic pair. Added to the Martin-Siggia-Rose-Janssen-de~Dominicis action \eqref{MSRJD_MHD}, it yields the corresponding action of the Leray-projected Langevin system
\begin{align}
 D_t\bm u-\nabla\cdot(\bm b\otimes\bm b)&=\nu\Delta\bm u-R^u_k\bm u+\bm f_u,&
 \partial_t\bm b+[\bm u,\bm b]&=\eta\Delta\bm b-R^b_k\bm b+\bm f_b,
 \label{eq:regulated-langevin}
\end{align}
with Gaussian forcing $\langle f_a^i(\bm p,t)f_a^j(-\bm p,t')\rangle=2\mathcal N^a_k(p)P^{ij}(\bm p)\delta(t-t')$ in the Ito sense. The regulated correlators carry a linear friction $R^a_k$, supported on $p\lesssim k$, and the energy balance of \eqref{eq:regulated-langevin} holds exactly.
Integrating the correlation entry of \eqref{eq:mhd-lo-propagator} over frequency gives the equal-time amplitude $D_a/A_a$. The spectra of the regulated theory are
\begin{align}
 E^R_a(p)&=\frac{p^2D_a(p)}{2\pi^2A_a(p)},&
 \tfrac12\langle|\bm a|^2\rangle&=\int_0^\infty E^R_a(p)\,dp .
\end{align}
For $p\gg k$ the cutoff and the forcing are exponentially small, and $E^R_a$ reduces to $E_a$ of \eqref{eq:mhd-energy-densities}.
Multiplying \eqref{eq:regulated-langevin} by $\bm u$ and $\bm b$ gives the shell balance
\begin{align}
 \partial_tE^R_a(p)&=T_a(p)-2\left(\nu_ap^2+R^a_k(p)\right)E^R_a(p)+F_a(p),&
 F_a(p)&=\frac{p^2\mathcal N^a_k(p)}{\pi^2},
\end{align}
with the bare diffusivities. The injection integrates to $\varepsilon_u$ and $\chi_k\varepsilon_u=\varepsilon_b$. The energy transfers $T_a$ stem from the nonlinear terms, using incompressibility, it follows
\begin{align}
 \bm u\cdot\left(\nabla\cdot(\bm b\otimes\bm b)-(\bm u\cdot\nabla)\bm u\right)
 -\bm b\cdot[\bm u,\bm b]
 =\nabla\cdot\left((\bm u\cdot\bm b)\,\bm b-\frac12|\bm u|^2\bm u-\frac12|\bm b|^2\bm u\right),
\end{align}
so $\int_0^\infty(T_u+T_b)\,dp=0$. The individual integrals of the transfers do not vanish as the Lorentz force and the induction term exchange energy between the fields. The total energy flux reads
\begin{align}
 \Pi_{\mathcal E}(p)=-\int_0^p\left(T_u+T_b\right)dq .
\end{align}
In a stationary state the shell balance gives
\begin{align}
 \Pi_{\mathcal E}(p)=\sum_{a}\int_0^p dq\left(F_a-2R^a_kE^R_a-2\nu_aq^2E^R_a\right) .
\end{align}
For $k\ll p$ the injection and the friction are integrated out, since $\mathcal N^a_k$ and $R^a_k$ decay as $\exp (-(p/k)^2)$. Below the dissipation scales the last term vanishes as $\nu,\eta\to0$. At the fixed point its relative size behaves as $\nu/\nu_*\propto(k/\Lambda)^{\eta_\nu}$. In the inertial range the flux is therefore constant,
\begin{align}
 \Pi_{\mathcal E}=\varepsilon_{\mathcal E}-\varepsilon^u_R-\varepsilon^b_R,\qquad
 \varepsilon^a_R=\int_0^\infty 2R^a_k(p)E^R_a(p)\,dp
 =\frac{1}{\pi^2}\int_0^\infty dp\;p^2R^a_k(p)\frac{D_a(p)}{A_a(p)} .
\end{align}
Inserting dimensionless quantities and $k^3D_*=8\pi^{3/2}\varepsilon_u/3$, the viscosity scale cancels and \eqref{eq:mhd-friction-loss} follows. 
Here $\hat{\mathcal N}^u_k=\hat p^2 \exp (-\hat p^2)$ and $\hat{\mathcal N}^b_k=\chi_k\hat{\mathcal N}^u_k$. In the same variables the injection reads
\begin{align}
	\frac{8}{3\sqrt\pi\,(1+\chi_k)}\int_0^\infty d\hat p\,\hat p^2(\hat{\mathcal N}^u_k+\hat{\mathcal N}^b_k)=1.
\end{align}
Kolmogorov's relation and the exact third-order laws of the introduction refer to the flux through the inertial range, not to the injected rate, $\varepsilon_{\mathcal E}$ must therefore be understood as $\Pi_{\mathcal E}$ whenever $\varepsilon_R\neq0$. This gives \eqref{eq:mhd-flux-constants}.
%